\documentclass[twocolumn,trackchanges]{aastex701}

\usepackage{amsmath}

\defcitealias{Montano2022}{JWM22}
\defcitealias{McHardy2023}{IM23}
\defcitealias{Cameron2012}{DTC12}
\defcitealias{Cackett2022}{EMC22}

\begin{document}

\title{Frequency-resolved Lags in Continuum Reverberation Mapping of the Dwarf Seyfert galaxy NGC\,4395} 

\author[]{Samuzal Barua}
\affiliation{Shanghai Astronomical Observatory, Chinese Academy of Sciences, 80 Nandan Road, Shanghai 200030, People’s Republic of China}
\email{}
\correspondingauthor{Samuzal Barua, Hengxiao Guo}
\email{samuzal.barua@gmail.com, hengxiaoguo@gmail.com}

\author{Hengxiao Guo}
\affiliation{Shanghai Astronomical Observatory, Chinese Academy of Sciences, 80 Nandan Road, Shanghai 200030, People’s Republic of China}
\email{}

\author[]{Federico Vincentelli}
\affiliation{Fluid and Complex Systems Centre, Coventry University, CV1 5FB,
UK}
\affiliation{INAF–Istituto di Astrofisica e Planetologia Spaziali, Via del Fosso del Cavaliere 100, I-00133, Roma, Italy}
\affiliation{School of Physics \& Astronomy, University of Southampton,
Southampton SO17 1BJ, UK}
\email{}

\author{Edward M. Cackett}
\affiliation{Wayne State University, Department of Physics \& Astronomy, 666 W Hancock St, Detroit, MI 48201, USA}
\email{}

\author{Mouyuan Sun}
\affiliation{Department of Astronomy, Xiamen University, Xiamen, Fujian 361005, People’s Republic of China}
\email{}

\author{Minfeng Gu}
\affiliation{Shanghai Astronomical Observatory, Chinese Academy of Sciences, 80 Nandan Road, Shanghai 200030, People’s Republic of China}
\email{}

\author{Wenwen Zuo}
\affiliation{Shanghai Astronomical Observatory, Chinese Academy of Sciences, 80 Nandan Road, Shanghai 200030, People’s Republic of China}
\email{}

\author{Jingbo Sun}
\affiliation{Shanghai Astronomical Observatory, Chinese Academy of Sciences, 80 Nandan Road, Shanghai 200030, People’s Republic of China}
\email{}

\author{Shu Wang}
\affiliation{School of Physics \& Astronomy, University of Southampton,18
Southampton SO17 1BJ, UK}
\email{}

\author{Jie Chen}
\affiliation{Department of Astronomy, School of Physics, Peking University, Beijing 100871, People's Republic of China}
\affiliation{Kavli Institute for Astronomy and Astrophysics, Peking University, Beijing 100871, People's Republic of China}
\email{}



\begin{abstract}
Recent work has focused on X-ray to UV/Optical reverberation mapping of supermassive black holes (SMBHs) and measured the delay between these emission bands as a function of temporal frequency. The traditional cross-correlation method has been used to recover a single lag---the lag centroid. The Fourier-based method, however, has the ability to improve on the cross-correlation method by computing frequency-resolved lags, thereby separating the lags from different sized regions, for instance, reprocessing from a disk or continuum from the broad-line region (BLR). We report frequency-resolved lags for the intermediate-mass black hole (IMBH) candidate NGC\,4395 using a maximum-likelihood approach. The observed lags follow a decreasing trend with increasing frequency, which cannot be  described by the disk reprocessing model alone and requires an additional component at low frequencies. The cross-correlation lags previously reported are recovered in the lag-frequency spectra at frequencies below \(0.1~\mathrm{day^{-1}}\) in the \textit{Swift} UVW2, \textit{U}, \textit{B} and \textit{V} bands. Furthermore, from simultaneous photometric monitoring, we find lags at frequencies below \(50~\mathrm{day^{-1}}\) from HiPERCAM on the GTC in the \(u_s, g_s, r_s, i_s, z_s\) bands, and at frequencies below \(7.32~\mathrm{day^{-1}}\) from the MuSCAT3 \(griz\) bands. The longer lags at low frequencies can be attributed to an additional reprocessor consistent with the BLR.
\end{abstract}



\section{Introduction} \label{sec:intro}

Current detectors are still unable to spatially resolve the innermost accretion disc \citep{Shakura1973} in the vast majority of sources, from stellar-mass black holes in X-ray binaries (XRBs) to supermassive black holes in active galactic nuclei (AGN). Reverberation mapping \citep{Blandford1982}, however, has emerged as a powerful tool to overcome this limitation by measuring the light-travel time delay between emission from two different locations in the disc, thereby providing insight into the dynamics and structure of material inflowing onto the black hole \citep[see][for a review]{Uttley2014, Cackett2021}. Reverberation mapping can also be extended to probe the X-ray emitting corona, as well as other surrounding regions far out to the broad-line region (BLR) \citep[see][for a review]{Netzer2015}.

Wavelength-dependent lags in AGN showed up in multiband photometric monitoring campaigns, where the lag increases with wavelength \citep[{\it e.g.,}\rm][]{Collier1998, Peterson1998, Sergeev2005}. This has been interpreted in the standard reprocessing paradigm, where UV/optical variations are reprocessed in the disc as a result of irradiation by X-rays from the compact source (the X-ray corona). In this scenario, the hotter part of the disc responds before the cooler outer disc, leading to UV variations well correlated with optical variations, with the optical lagging behind the UV \citep{Collier1998, Collier1999, Cackett2007}. The UV/optical delay depends on the actual temperature profile of the accretion disc. In the standard Shakura-Sunyaev disc (SSD; \citet{Shakura1973}), the temperature profile follows $T(R) \propto R^{-3/4}$, which in turn yields a lag-wavelength relation of the form $\tau(\lambda) \propto \lambda^{4/3}$. This relation is usually fitted with a simple model of the form $\tau = \tau_0[(\lambda / \lambda_0)^{4/3} - 1]$, where $\lambda_0$ is the wavelength of the reference band and $\tau_0$ is the normalized lag, which depends on the black hole mass and accretion rate of the source \citep{Sergeev2005, Cackett2007}. However, this standard picture is disputed in the context of conflicting delay measurements.

Continuum reverberation mapping with {\it Swift}, which enables multiple visits per day at higher cadence, showed that the reprocessing of UV/optical variations \citep{Shappee2014, McHardy2014} results from irradiation of the disc by high-energy photons. Further evidence came from {\it XMM-Newton} observations, which enabled simultaneous coverage of the X-ray and UV bands \citep{McHardy2016}. The measured lags were longer than expected for a standard accretion disc, possibly owing to the contribution of an extended reprocessor---most likely the broad-line region (BLR) \citep{Korista2001, Korista2019}. The largest deviation, however, appeared in the \textit{u} band \citep[e.g.][]{Edelson2019}, which is known to be dominated by Balmer continuum emission.

Lags longer than expected became apparent in the AGN STORM (Space Telescope and Optical Reverberation Mapping) campaigns \citep{Edelson2015, Fausnaugh2016} and in other photometric monitoring campaigns \citep{Edelson2017, Cackett2018, McHardy2018, HernndezSantisteban2020, Cackett2020, Vincentelli2021, Guo2022a, Guo2022b}. The clearest example showing the contribution of the BLR continuum, which lengthens the observed lag, is NGC 4593, confirmed through \textit{Swift} and \textit{HST} monitoring \citep{Cackett2018}. \citet{McHardy2018} further demonstrated lags in NGC 4593 arising from disc reprocessing plus the BLR continuum by modelling the UV/optical light curves, in which a rapid response is associated with the disc and a slower response with the BLR. More recent intensive multi-wavelength reverberation mapping campaigns have revealed clear excesses near the Balmer and possibly Paschen jumps, confirming diffuse continuum emission from the BLR in NGC 4151 \citep{Feng2026} and MCG\,+08-11-11 \citep{Kynoch2026}.

Disc reprocessing generally occurs on short timescales, typically minutes to a few days, whereas the BLR timescale is longer, generally a few tens of days. By filtering the light curves on these two variability timescales, one can measure lags on short and long timescales independently. When long-term variations were filtered out, the reprocessing lags in NGC 5548 \citep{McHardy2014} and NGC 4395 \citep{McHardy2018} were found to be longer than expected, with the additional lag attributed to the BLR. Once the long-term variations were removed, the expected reprocessing lag was recovered. This approach has since been used to recover the expected delay in NGC\,7469 \citep{Pahari2020} and Mrk\,110 \citep{Vincentelli2021}.


\begin{figure}
\includegraphics[width=0.47\textwidth]{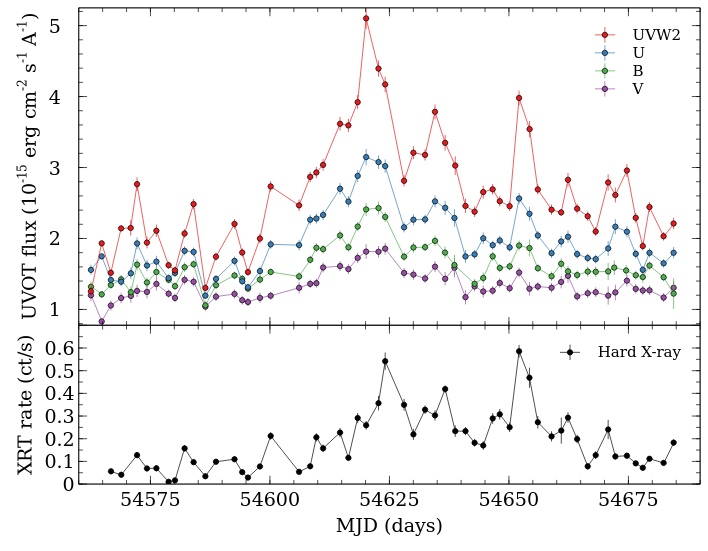}
\caption{Light curves of NGC 4395 produced from the 2008-2009 {\it Swift} campaign. The top panel shows the W2, U, B, and V bands, and the bottom panel shows the hard X-ray band (2--10 keV). The light curves are reproduced from section 1 data as used by \citet{Cameron2012}}. 
\label{swift_lcurve}
\end{figure}

Separating lags on two different timescales has already been demonstrated in the X-ray reverberation technique, with a short lag at high frequency (short timescale) and a longer lag at low frequency (long timescale) \citep{Fabian2009}. Given high-quality data and an optimum count rate in each light curve band, X-ray reverberation lags have been measured using the standard Fourier method \citep[see][and references therein]{Uttley2014}. Sometimes X-ray count rates are irregularly sampled, mostly because of background flaring and/or observations with telescopes in low-Earth orbits ({\it e.g.},\ \textit{NuSTAR}, \textit{RXTE}), producing periodic gaps in the light curves. This can be overcome using non-standard Fourier approaches that rely on interpolation and non-interpolation methods \citep[{\it e.g.},\rm][]{Miller2010,Zoghbi2013,Walton2013,Kara2015,Wilkins2019,Griffiths2021,Zoghbi2021,Lewin2022,Barua2026}.

The approach of resolving lags at different frequencies (or on different timescales) has now been extended to UV/optical continuum reverberation mapping by \citet[][hereafter \citetalias{Cackett2022}]{Cackett2022}, using the maximum-likelihood technique \citep[see also][]{Lewin2023, Lewin2024}. Generally, UV/optical light curves are irregularly sampled because of bad weather during ground-based observations. Applying this approach makes it possible to isolate the reprocessing lag on different timescales---that is, from reprocessing regions of different sizes and locations. Here, we use the maximum-likelihood approach to compute the frequency-resolved lags in NGC~4395, with the aim of recovering the time-domain lags measured in previous campaigns. In addition, we perform transfer-function modelling of the observed lag spectra to decouple the low and high frequency lags.


NGC\,4395 \citep{Filippenko1989} is the nearest dwarf Seyfert~1 galaxy ($D = 4.3 \pm 0.4~\mathrm{Mpc}$; \citealp{Thim2004}), hosting an intermediate-mass black hole. Its black hole mass is estimated to lie between \(1 \times 10^{4}\,M_{\odot}\) \citep{Woo2019} and a few \(\times 10^{5}\,M_{\odot}\) \citep{Peterson2005,denBrok2015}, although the exact value remains disputed. The multi-wavelength campaign of NGC\,4395 by \citetalias{Cameron2012} showed that the source exhibits correlated X-ray/UV/optical variability, with the UV/optical bands lagging the X-ray emission by less than a day. In another campaign using MuSCAT3 with the \textit{griz} filters, the source showed lags in the \textit{r}, \textit{i}, and \textit{z} bands relative to the \textit{g} band of \(7.7_{-1.1}^{+1.0}\), \(14.2_{-1.3}^{+1.2}\), and \(20.8_{-2.1}^{+1.9}\) minutes, respectively \citep[][hereafter \citetalias{Montano2022}]{Montano2022}. More recently, simultaneous monitoring with HiPERCAM on the 10.4\,m GTC revealed lags in the \(g_s\), \(r_s\), \(i_s\), and \(z_s\) bands relative to the \(u_s\) band of \(390\pm18\), \(585\pm19\), \(615\pm23\), and \(698\pm33\)\,s, respectively \citep[][hereafter \citetalias{McHardy2023}]{McHardy2023}. These lags were obtained from time-domain analysis of the light curves using the cross-correlation function (CCF), which we recover in the lag-frequency spectra. 

The paper is structured as follows. In Section~\ref{sec:3}, we outline the methodology adopted here to produce a lag spectrum. Section~\ref{sec:2} presents the observations and the data reduction procedure. We report the results of the frequency-resolved lag analysis in Section~\ref{sec:4}. In Section~\ref{sec:5}, we present the modelling of the lags using response functions. The findings and their interpretation are described in Section~\ref{sec:6}, and a brief summary is given in Section~\ref{sec:7}.

\section{Maximum-likelihood approach} \label{sec:3}
The maximum-likelihood method was first outlined in \citet{Miller2010}, elucidating its applicability to X-ray light curves. The technique was further developed by \citet{Zoghbi2013}, who explicitly extended it to the analysis of X-ray light curves in a time-lag implementation. When applied, the method performs a Monte Carlo simulation and yields results comparable to those of the standard Fourier transform method. It has also been applied to X-ray and UV/optical light curves ({\it e.g.,}\ \citealp{Walton2013, Zoghbi2021, Cackett2022}). This work uses the publicly available tool {fqlag}\footnote[1]{\url{https://github.com/zoghbi-a/fqlag}} for calculating the lag. We give a brief overview of the technique here; for more detailed explanations, we refer the reader to \citet{Zoghbi2013}.


Given the observed data, the likelihood method estimates the most probable variability power and time lag. A model is first constructed, typically parameterized as power and lag in the pre-defined frequency bins, or following a functional form such as a power-law. A likelihood function is then constructed by comparing this model to the data through the expected covariance of the light curve, which is determined by the power spectral density (PSD) (via the autocorrelation function) and, for the lag, by the cross-spectrum (via the cross-correlation function), thereby yielding the lag-frequency spectrum. In the two-band case, the covariance matrix incorporates the band of interest and a reference band, forming a Gaussian likelihood function under the assumption that the power and lag are piecewise constant across frequency bins. The likelihood function is maximized to obtain the final result, which is the lag.

Otherwise stated, the auto-covariance can be written as:
\begin{equation}
A(\tau) = \int_{-\infty}^{+\infty} D(f) cos(2\pi f\tau) \,df
,\end{equation}
where $\tau$ is the time difference between the each time pair of the light curves, $f$ is the temporal frequency, and $D(f)$ is the PSD, modeled as a sum over frequency bins ($D(f) = \sum_i D_i$). Similarly, the cross-covariance can be written as:

\begin{equation}
C(\tau) =  \int_{-\infty}^{+\infty} D(f) |\psi_f| cos(2\pi f\tau - \phi_f) \,df  
\end{equation}

Where $|\psi_f|$ and $\phi_f$ represent amplitude and phase of the transfer function, which are associated with the light curves and are modeled as piecewise functions of frequency. If the light curves are formed from such a Gaussian process, we can construct a likelihood function and maximize it to obtain the best values for $|\psi_f|$ and $\phi_f$. The phase lag $\phi_f$ can then be converted to time lag by dividing by $2\pi f$ \citep[see][for more detail] {Zoghbi2013}.

\section{Observation and data reduction} \label{sec:2}

\subsection{\it Swift}
NGC\,4395 was monitored by \textit{Swift} \citep{Gehrels2004} from 2008 April to 2009 March, with 1~ks exposures at an approximately 2-day cadence. The observations were interrupted between 6 August and 21 October 2008 because the source was too close to the Sun during this period. The observations were therefore separated into two intervals: Section~1 (April--August 2008) and Section~2 (October 2008--March 2009).

We produced the {\it Swift} UVOT \citep{Roming2005} light curves using the  publicly available Python code\footnote[2]{https://github.com/KarlenS/swift-uvot-analysis-tools}, which uses the HEASARC tool {\small UVOTSOURCE}\footnote[3]{https://www.swift.ac.uk/analysis/uvot/}. We used a circular source region of radius 5 $\arcsec$ and a larger source-free region of radius 15 $\arcsec$ for the background. The source region overlaps the detector area for some specific exposures, providing low data counts; therefore, those exposures were excluded \citep{Edelson2015}. Finally, all the short exposures were summed over the complete duration to obtain the net light curve. {\it Swift} light curves in the UVOT bands U, B, V, and UVW2 from section\,1 data are shown in Fig.\ref{swift_lcurve}.

{\it Swift} XRT \citep{Burrows2005} light curve was produced using the online version of the {\it Swift}-XRT products generator, which uses {\tt Heasoft v6.32}. The tool is publicly available and provided on the {\it Swift} website\footnote[4]{https://www.swift.ac.uk/user\_objects/index.php} \citep{Evans2007}. We show the hard X-ray band in the bottom panel of Fig.\ref{swift_lcurve}.  The X-ray observations were taken in the photon counting (PC) mode. We imposed the selection criterion for the extraction regions: the source radius is of 1.2\arcmin and an annulus background region of radii from 2.3 to 7\arcmin.

\begin{figure*}
\centering
\includegraphics[width=\textwidth]{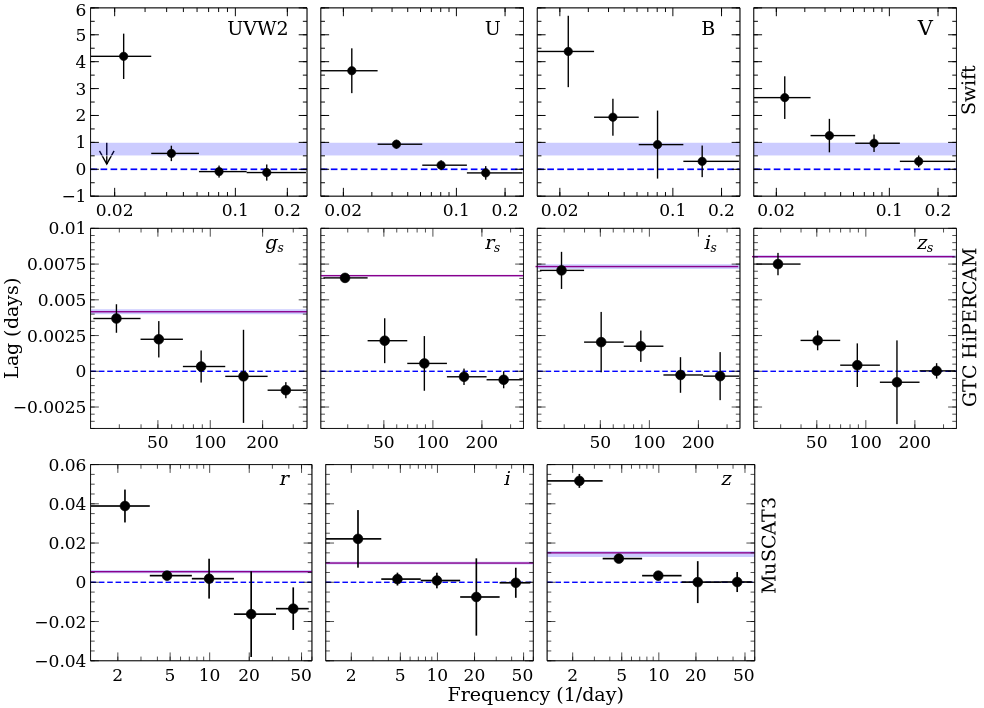}
\caption{Lag--frequency spectra for NGC\,4395 obtained from \textit{Swift} (top panel), GTC HiPERCAM (middle panel), and MuSCAT3 (bottom panel) observations. The blue strips show the CCF lag uncertainties for \textit{Swift} from \citet[][hereafter \citetalias{Cameron2012}]{Cameron2012}, for GTC HiPERCAM from \citetalias{McHardy2023}, and for MuSCAT3 from \citetalias{Montano2022}, whereas the purple horizontal lines indicate the lag centroids. In the top panel, the downward arrow indicates a lag of less than 1 day (for all bands). The \textit{Swift} observing cadence of \(\sim\!2\) days restricts the high frequency range to \(<0.3~\mathrm{day^{-1}}\) (the Nyquist frequency).}
\label{lag_spectra}
\end{figure*}

\subsection{\rm GTC HiPERCAM}

NGC 4395 was observed by HiPERCAM \citep{Dhillon2021} on the 10.4m GTC\footnote[5]{http://www.gtc.iac.es/} for 6 hours in the period 16 April 2018 (MJD 58224.87) -- 17 April 2018 (MJD 58225.13). HiPERCAM is a quintuple-beam imager consisting of $2048 \times 1024$ pixel frame-transfer CCD cameras. It uses $ugriz$ filter bands that split the incoming white light into the respective colors. Details of the data reduction procedure are described in \citetalias{McHardy2023}, and we use those light curves here. The observation was largely affected after 8000 s (after the start of the observation), possibly caused by spurious count-rate variations due to rapid positional changes. Therefore, cross-correlation lag measurement is restricted to the first 8000 s by \citetalias{McHardy2023}. Light curves of the same duration are used in this work, which we further binned by a factor of 4. Oversampling of the light curves is carried out in order to make them usable in the non-standard Fourier technique for the lag measurement \citep[e.g.][]{Zoghbi2021}, and in particular the used binning has been found here to provide best fit modelled PSD. 

\subsection{\rm MuSCAT3}
The optical continuum reverberation mapping result of NGC 4395 was reported by \citetalias{Montano2022} based on observation with MuSCAT3 \citep{Narita2020} on the 2 m Faulkes North Telescope (FTN), which is a part of the Las Cumbres Observatory (LCO) Global Telescope Network \citep{Brown2013}. The MuSCAT3 camera is made up of a four-channel imager that has a field of view of $9\arcmin.1 \times 9\arcmin.1$ and 0\arcsec.27 pixels, allowing it to observe in the $griz$ bands simultaneously. 
We use the light curves from \citetalias{Montano2022} here.
We applied binning to the data by a factor of 4 to the data to compute the lag-frequency spectrum using the light curves (see section \ref{sec:3}). 

\section{Frequency-resolved lag measurement} \label{sec:4}

We compute lag--frequency spectra across the X-ray to optical bandpass for the \textit{Swift}, GTC HiPERCAM, and MuSCAT3 observations. For \textit{Swift}, lags are calculated between the 2--10\,keV X-ray band and the UVW2, U, B, and V bands, whereas for GTC HiPERCAM we calculate lags between the optical bands \(u_s\), \(g_s\), \(r_s\), \(i_s\), and \(z_s\), taking \(u_s\) as the reference band. Similarly, for MuSCAT3, lags are calculated for photometric monitoring in the \textit{griz} filter bands, taking \(g\) as the reference band. Here, the same reference bands are adopted as in the time-domain analysis, so that the lags can be compared with the frequency-domain results. The hard X-ray band is used for \textit{Swift} \citepalias{Cameron2012}, the \(g\) band for MuSCAT3 \citepalias{Montano2022}, and the \(u_s\) band for GTC HiPERCAM \citepalias{McHardy2023}.

Lags are calculated in 5 logarithmically spaced bins for \textit{Swift} and 6 for GTC and MuSCAT3. The bins are dictated by the binning and data quality, where lower cadence restricts to a minimum of 5 bins in \textit{Swift} data. Lags are computed in some predefined frequency bins between \(0.017\text{--}0.209~\mathrm{day^{-1}}\) for \textit{Swift}, \(1.567\text{--}62.5~\mathrm{day^{-1}}\) for MuSCAT3, and \(21.816\text{--}360.029~\mathrm{day^{-1}}\) for GTC. In addition, we incorporate two frequency bins at the boundaries of the defined frequency ranges. The low frequency bin extends to 1/2 times the lowest frequency (which is the inverse of the total duration of the observation), while the high frequency bin extends to twice the Nyquist frequency, beyond which the PSD is dominated by Poisson noise. In general, the bins at the start and end are biased \citep{Zoghbi2021}, due to which the lags computed for the boundary bins are not reported. Due to bias, we include the two additional frequency bins in the data but not in the modelling.
We use the first section of the dataset used by \citetalias{Cameron2012} to compute the lag-frequency spectra. None of the bands in the second section show smooth behaviour in the lag spectra, which did not allow the {\small CCF} lags to be identified. Indeed, we noticed that the Fourier frequencies at the boundaries are highly biased. This dataset was therefore excluded from the lag analysis.

We estimate the uncertainties on the computed lags through a Markov Chain Monte Carlo (MCMC) analysis. The best-fit lag values are first obtained by numerical maximization of the likelihood function. Subsequently, the MCMC is run to sample the posterior distribution around the best fit and drive the uncertainties. The quoted uncertainties are at the $1\sigma$ level and are derived from the standard deviation of the posterior chain. It should be ensured that all lags follow a Gaussian probability density when estimating the likelihood function (i.e., in the modelling). When any frequency bin is inconsistent with a Gaussian distribution, it can be combined with its adjacent bin to increase the signal-to-noise ratio. Consequently, the two highest-frequency bins are combined in each set, resulting in four bins for {\it Swift} and five bins for MuSCAT3 and GTC. The observed lags as a function of frequency are presented in Fig.\,\ref{lag_spectra}. The lag-frequency spectra computed from the MuSCAT3 data are not as smooth as those obtained from {\it Swift}, GTC, and lags from other campaigns ({\it e.g.}, NGC 5548; \citetalias{Cackett2022}), which is most likely caused by the data being coarsely sampled. 


\begin{figure*}
\includegraphics[width=0.3\textwidth]{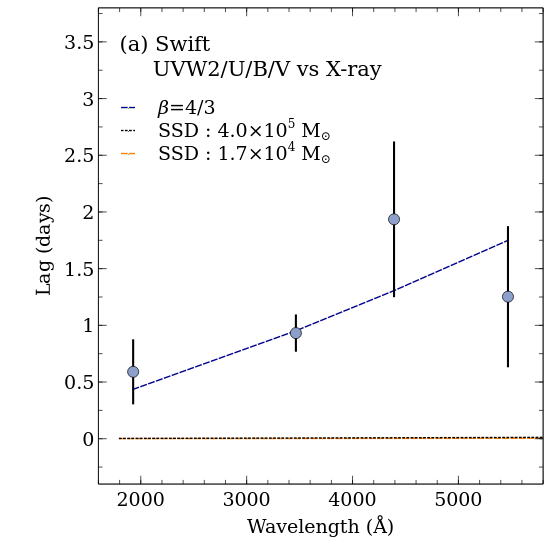}
\includegraphics[width=0.3\textwidth]{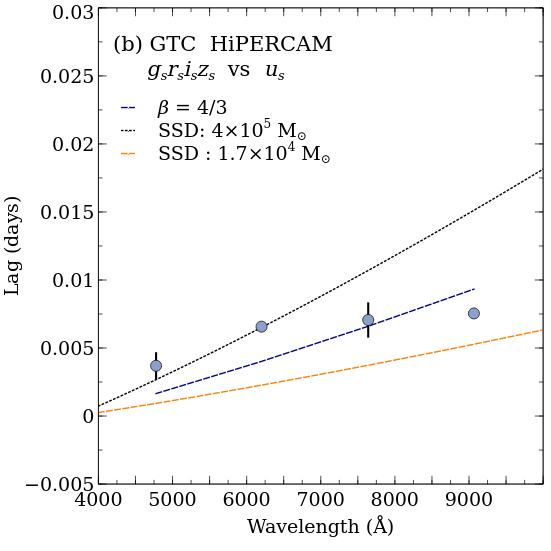}
\includegraphics[width=0.3\textwidth]{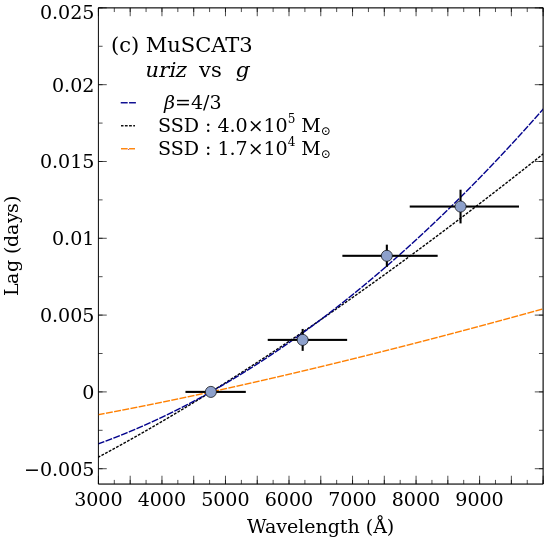}
\caption{Frequency-resolved lags versus wavelength calculated between UVW2, U, B, V, and hard X-ray for {\it Swift}; $g_s r_s i_s z_s$ and $u_s$ for GTC; and $uriz$ and $g$ bands for MuSCAT3 observations. The dashed lines are the fit to the function $\tau = \tau_0((\lambda / \lambda_0)^\beta -1)$, where $\beta \,= 4/3$. Lags are consistent with the {\small CCF} results from (a) {\it Swift} in $\rm 0.032-0.059 ~day^{-1}$, (b) GTC in $\rm 21.816-38.223 ~\rm day^{-1}$, and (c) MuSCAT3 in $\rm 1.567-3.276 ~day^{-1}$ frequency bins.  Black dotted and orange dashed lines are the expected SSD model lags for black hole masses of $4 \times10^5 M_{\odot}$ and $1.7 \times10^4 M_{\odot}$, respectively}
\label{lamda-lag}
\end{figure*}

\subsection{Recovering time-domain lags} \label{sec:compare}
Following \citetalias{Cackett2022}, we compare the time-domain results obtained from CCF with our frequency-domain lags in NGC\,4395, and find that all reported CCF lags lie within the observed frequency ranges. The CCF lags of less than 1 day reported by \citetalias{Cameron2012} from {\it Swift} observations are recovered in the lag--frequency spectra at frequencies below $0.1~\rm day^{-1}$, specifically in the frequency bin $0.032$--$0.059~\rm day^{-1}$. Similarly, the CCF lags of \citetalias{McHardy2023} from the GTC observation lie below $50~\rm day^{-1}$, in the frequency bin $21.816$--$38.223~\rm day^{-1}$. The lags of \citetalias{Montano2022} from the MuSCAT3 observation are recovered in the lag-frequency spectra at frequencies below $7.32~\rm day^{-1}$, in the frequency bin $1.567$--$3.276~\rm day^{-1}$. The recovered lag values in these frequency bins from the three detectors are shown in Table~\ref{table1}, and the lags are plotted against the corresponding wavelength bands in Fig.\,\ref{lamda-lag}.
\begin{table}
\centering
\caption{Lags as a function of frequency (consistent with the CCF findings) measured relative to the hard X-ray band for {\it Swift}, the $u_s$ band for GTC, and the $g$ band for MuSCAT3 (see text, Section\,\ref{sec:compare}).}
\setlength{\tabcolsep}{2.5pt}
	\begin{tabular}{lllllll}
		\hline 
        \hline
		Telescope & \multicolumn{2}{l}{Wavelength}  & Frequency &     Lag  \\
                  &   band   & \textup{\AA}         &  $\rm day^{-1}$ & days \\
		\hline
		{\em Swift} & UVW2 & 1928 & 0.032-0.059 & $0.06 \pm 0.29$   \\ 
                    & U    & 3465 &             & $0.93 \pm 0.16$ \\
                    & B    & 4392 &             & $1.9 \pm 0.7$ \\
                    & V    & 5468 &             & $1.3 \pm 0.6$  \\
        {GTC}       & $g_s$ & 4788 & 21.816–38.223 & $0.0037 \pm 0.0010$ \\
                    & $r_s$ & 6201 &               & $0.0065 \pm 0.0003$ \\
                    & $i_s$ & 7640 &               & $0.0070 \pm 0.0013$ \\
                    & $z_s$ & 9066 &               & $0.0075 \pm 0.0002$ \\
        {MuSCAT3}   & $r$   & 6215 & 1.567–3.276   & $0.0034 \pm 0.0007$ \\
                    & $i$   & 7540 &               & $0.0088 \pm 0.0007$ \\
                    & $z$   & 8700 &               & $0.0120 \pm 0.0011$ \\	
		\hline
	\end{tabular}
	\label{table1}
\end{table}
We fit them using the lag-wavelength relation $\tau = \tau_0[(\lambda/\lambda_0)^\beta - 1]$ \citep[{\it e.g.,}\rm][]{Edelson2019}, where $\beta\,(=4/3)$ is the power-law index, $\tau_0$ is the normalization, and $\lambda_0$ is the wavelength of the reference band. This indicates that the lags in the corresponding frequency bins follow the relation $\tau \propto \lambda^{4/3}$. 


\section{Modelling the lag-frequency spectra} \label{sec:5}

We begin by modelling the observed lag-frequency spectra using the same models as \citetalias{Cackett2022}. Following their modelling prescription, we first construct an accretion-disc transfer function (see their Eq.~3) for each wavelength of interest, in order to test whether the disc reprocessing model can adequately describe the observed lag-frequency spectra. The disc reprocessing model is constructed following the description of \citet{Cackett2007}, which is characterized by disc temperatures in the faint state (\(T_F\)) and in the bright state (\(T_B\)). By adjusting these two temperatures in Eq.~13 of \citet{Cackett2007}, we recover approximate values of \(\tau_0\) consistent with those obtained from fits to the wavelength-lag relation \(\tau = \tau_0[(\lambda/\lambda_0)^\beta - 1]\). Consequently, we obtain a good match at \(T_F = 10160\)~K and \(T_B = 37870\)~K for \textit{Swift},
with \(\tau_0 \sim 0.00015\)~day; \(T_F = 3883\)~K and \(T_B = 4001\)~K for GTC, with \(\tau_0 \sim 0.004\)~day; and \(T_F = 1950\)~K and \(T_B = 2000\)~K for MuSCAT3, with \(\tau_0 \sim 0.005\)~day. Having obtained roughly similar values of $\tau_0$, we proceed to the modelling with the aid of the $T_F$ and $T_B$ values. Additionally, the wavelength-dependent lags predicted by the SSD model are assessed only for illustrative purposes, and they appear comparable only in the MuSCAT3 data for a black hole mass of $4\times10^{5}\,M_{\odot}$ \citepalias[see][for details of the SSD lags]{Montano2022}.

The disc transfer function is defined as:
\begin{equation}
\begin{split}
 \psi_\nu (\tau, \lambda) = \int_{R_{in}}^{R_{out}} \int_{{0}}^{2\pi} \frac{\delta B_\nu}{\delta T} \frac{\delta T}{\delta L_x} \frac{R~dR~cos\,i~d\theta}{D^2} \\
 \times  \delta (\tau - \frac{R}{c}(1 + sin\,i~cos\,\theta)) 
\end{split}
\end{equation}
Where $B_\nu$ is the Plank function, $L_x$ is the ionizing luminosity, $R$ is the disc radius that extends between inner and outer radii ($R_{in}$, $R_{out}$), $i$ is the disc inclination, and $D$ is the distance \citep{Cackett2007}.

Assuming an inclination angle of \(31^{\circ}\) from X-ray timing-spectral analysis (Barua et al., in prep.), we compute the transfer function (\(\psi_A(t)\)) at each wavelength of interest and the transfer function of the reference band (\(\psi_B(t)\)). The Fourier transform of the light curve of the band of interest is taken, \(A(f) = \psi_A(f)\,d(f)\), followed by the Fourier transformation of the reference band, \(B(f) = \psi_B(f)\,d(f)\). Multiplication of the complex conjugate of \(B(f)\) with \(A(f)\) gives \(|d(f)|^2\,\psi_B^{*}(f)\,\psi_A(f)\), which encodes the phase information \(\phi(f)\). We convert this phase lag into the time lag, \(\tau(f) = \phi(f)/2\pi f\), where \(f\) is the Fourier frequency.

\begin{figure*}
\centering
\includegraphics[width=\textwidth]{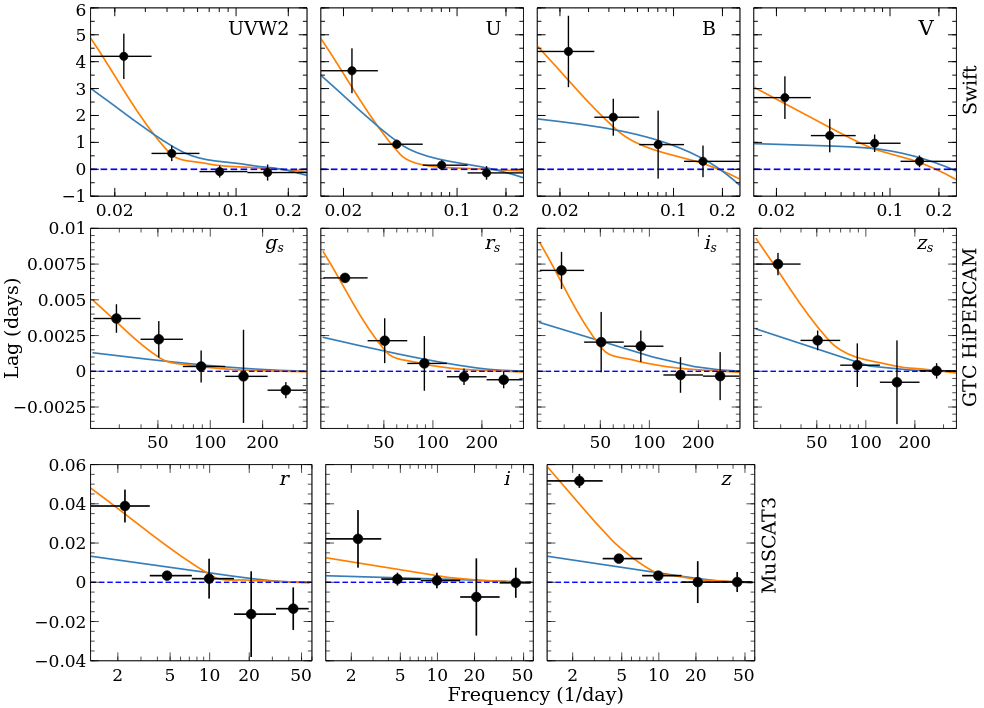}
\caption{ Modelling of the lag-frequency spectra for NGC\,4395 from \textit{Swift} (top panel), GTC HiPERCAM (middle panel), and MuSCAT3 (bottom panel) observations. The blue lines represent the disc reprocessing model, whereas the orange lines represents a model combining reprocessing from the disc and an extended reprocessor.}
\label{modeling}
\end{figure*}

The reprocessing model lags are shown in Fig.\,\ref{modeling}, indicated by the blue lines. The model appears to fit well at higher frequencies, whereas the lags tend to flatten below certain cutoff frequencies in some wavelength bands. At the lowest frequencies, the model lags diverge from the observed lags, suggesting that an additional reprocessor contributing to the longest lags may be involved. We perform a standard $\chi^2_\nu$ fitting to the data using this disc model, which yields a reduced $\chi^2_\nu = 24.65/15$ for {\it Swift} (16 data points across the UVW2--V bands), $81.3/19$ for GTC ($g_s$--$z_s$ bands), and $33.04/14$ for MusCAT3 ($r$--$z$ bands). Thus, the reprocessing scenario can describe the shorter lags at high frequencies but fails to describe the longer lags at low frequencies, consistent with the results found for other Seyfert 1 galaxies, for instance NGC\,5548 \citepalias{Cackett2022} and Mrk\,335 \citep{Lewin2023}.

\begin{figure}
\vspace{-0.8cm}
\includegraphics[width=0.5\textwidth]{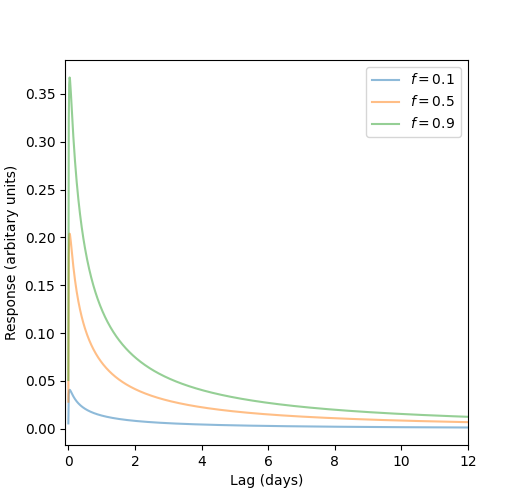}
\caption{Combined response of the disc reprocessing and the BLR continuum for different BLR fractions. The response is plotted using U band from {\it Swift} for $f=0.1$ (blue line), $f=0.5$ (orange line) and $f = 0.9$ (green line).}
\label{combined_response}
\end{figure}

We therefore subsequently applied a two-component model, as prescribed in \citetalias{Cackett2022}. The model combines two reprocessors: one involving reverberation off a geometrically thin, optically thick accretion disc, and the other involving reverberation off a distant BLR-like reprocessor. To model the lags due to the distant reprocessor, we use a log-normal response function of the form 
\begin{equation}
\psi (t) = \frac{1}{S\,\sqrt{2\pi}\,t} {\rm exp}^{-(ln\,t - M)^2/(2S^2)}
\end{equation}
where \(t\) is the time in days. The parameters \(M\) and \(S\) determine the shape of the response: for large \(S\) the response broadens, while for smaller \(M\) the response peaks at a shorter lag. This response is then added to the disc reprocessing model, giving a combined total response defined as
\begin{equation}
\psi_2(t) = (1-f)\,\psi_{\mathrm{disc}}(t) + f\,\psi_{\mathrm{BLR}}(t),
\end{equation}
where \(f\) is the fraction of the BLR contribution, \(\psi_{\mathrm{disc}}(t)\) is the disc response function, and \(\psi_{\mathrm{BLR}}(t)\) is the response function of the BLR. We normalize both response functions so that their total area is unity. For demonstration purposes, we present the total response function \(\psi_2(t)\) for different BLR fractions (\(f=0.1\) (blue line), \(f=0.5\) (orange line), and \(f=0.9\) (green line)) in Fig.~\ref{combined_response}.

The total model is applied to fit the observed lag spectra, with $f$ allowed to vary independently between 0.1 and 0.9 in each wavelength band. Following \citetalias{Cackett2022}, we adopt a median of the log-normal distribution function of $e^M = 0.06$, taken from the previous measurement of the $\rm H\alpha$ lag \citep{Woo2019}, and $S = 1.1$ for an extended reprocessing region. Modelling with the combined response provides a better description of the lag spectra, with a reduced $\chi^2_\nu = 9.66/11$ for {\it Swift}, where $f$ ($=4$) is a free parameter in each waveband, $12.19/15$ for GTC with $f=4$, and $13.53/11$ for MuSCAT3 with $f=3$. The resulting frequency-resolved lags from the two-component modelling are presented in Fig.\,\ref{modeling}, indicated by the orange lines. 
We also allow $e^M$ to vary from 0.001 to 0.5 days. This places only a weak constraint on $e^M$, but yields a reasonable upper limit of $<0.1$ days at the $1\sigma$ confidence level, consistent with the measured $\rm H\alpha$ lags \citep{Cho2021, GuHuapeng2024}. 

\section{Discussion} \label{sec:6}

We have calculated frequency-dependent X-ray to optical lags for the dwarf Seyfert nucleus NGC\,4395 using \textit{Swift}, HiPERCAM on GTC, and MuSCAT3 campaigns. This target has been well studied across the X-ray/UV/optical bands, where the emission variability is well correlated. Traditional cross-correlation analysis yields only a single lag; we therefore applied the frequency-resolved approach to decouple reverberation from a standard accretion disc from that of a distant reprocessing region, consistent with the BLR. Lags from previous multi-band campaigns are successfully recovered in the lag-frequency spectrum.

The reported lags show a decreasing trend with increasing frequency, with consistently longer lags in the lowest frequency bins and values approaching zero above some cutoff frequencies. The lag spectra indicate that most lags in the higher frequency bins do not follow a smooth decreasing trend, or that their variation is not dramatic, unlike the lower frequency lags, which are generally consistent with zero in some bands. Depending on the data sampling and observing cadence, the number of frequency bins was taken to be between 5 (minimum) and 6 (maximum). Time-domain lags derived from the CCF by \citetalias{Cameron2012}, \citetalias{McHardy2023}, and \citetalias{Montano2022} are mostly recovered at lower frequencies in the frequency-resolved lag spectra. The \textit{Swift} light curves from the 2008--2009 campaigns were obtained with a cadence of approximately 2~days and show a cross-correlation peak at zero lag, consistent with UV/optical lags relative to the hard X-rays of less than one day. The lag--frequency spectra recover this lag at Fourier frequencies below $\sim0.1~\mathrm{day^{-1}}$. Moreover, the CCF lags of \citetalias{McHardy2023}, obtained from shorter-timescale variability, appear in the lowest frequency bins, at Fourier frequencies below $50~\mathrm{day^{-1}}$, while the lags reported by \citetalias{Montano2022} appear at frequencies below $7.32~\mathrm{day^{-1}}$.
%

Lags longer than the expected reprocessing timescale became apparent in NGC 4395. The continuum emission region was found to be 3.6 and 1.2 times larger than the standard-sized disc reprocessing model predictions for a black hole mass of $1.7 \times 10^4$ and $4 \times 10^5 M_\odot$, respectively \citepalias{Montano2022}. The recent result of \citet{YuPan2026} also indicates a larger disc size by a factor of 2 for a black hole mass of order $\sim10^4 M_\odot$. We see that the observed lags are roughly consistent with the SSD prediction for a mass of $\sim10^5 M_\odot$ from the MuSCAT3 data, while for $\sim10^4 M_\odot$ the disc appears to be larger by $\sim1.5$ times.
These deviations are seen by comparing the lag-wavelength relation from the {\small CCF} results with the SSD model using the method outlined in \citet{Fausnaugh2016} and \citet{Edelson2017}. 

The scaling relation between lag and luminosity predicted by the SSD model also posits that substantial contributions to the optical variability come as a part of the BLR continuum, where the lag depends on the luminosity. A tight correlation was found in \citetalias{Montano2022} between the lag $\tau$ and the continuum luminosity $L$ at $\rm 5011\,\AA$ for AGN including NGC 4395, where $\tau \propto L_{5100}^{1/2}$, suggesting that luminosity could be a primary driver of the size of the continuum emission region $R$. The relationship between size $R$ and luminosity $R \propto L_{5100}^{1/2}$ showed a similar scaling relationship of the BLR radius with luminosity $R_{\rm BLR} \propto L_{5100}^{1/2}$ \citep{Bentz2013}. It is similar to what was found 
from the V-band continuum lags in luminous Seyfert galaxies by \citet{Netzer2022}, which follows $\tau \propto L_{5100}^{1/2}$, suggesting that the BLR contributes substantially to the optical continuum lag. The addition of NGC 4395 to the sample extends the $\tau \propto L_{5100}^{1/2}$ relationship towards low luminosity by \citetalias{Montano2022}, providing further evidence of the contribution of the BLR continuum to the optical variability. Recent results of \citet{Miller2026} obtained by adding a sample of 18 AGN to existing lag measurements also found that $\tau \propto L_{5100}^{1/2}$ relation is consistent with the predicted $\tau \propto L^{1/2}$, which is expected for both the disc and the BLR, consistent with the scenario in which reverberation is either from the disc or the BLR. The resulting scaling relation is nearly indistinguishable between the disc and the BLR.

The lag--wavelength relation in NGC\,4395 has been observed to be consistent with \(\tau \propto \lambda^{4/3}\), as expected for reprocessing in a standard accretion disc \citep[\citetalias{Montano2022};][]{YuPan2026}. However, this is not always the case, as \citetalias{McHardy2023} found that the lag flattens at long wavelengths, which indicates the presence of an outer edge to the reprocessing region in NGC\,4395. There is very little increase in lag with wavelength in the longest optical bands, which points to a truncation radius \(R_{\rm out}\) rather than an infinite disc. For the commonly adopted black hole mass of \(3.6 \times 10^5 M_\odot\), their truncated disc models yield \(R_{\rm out} \sim 1700 R_g\) with zero spin. This interpretation contrasts with the results of this work, although a similar flattening is seen in the frequency-resolved lags at the lowest-frequency bins (Fig.\,\ref{lamda-lag}, {\it middle panel}). These lags can be accounted for by the two-component (disc plus BLR) model adopted here. We caution, however, that the present interpretation may benefit from a physically motivated BLR model, which could offer additional insight into the origin of these lags.  Nevertheless, it should be noted that BLR lags contribute to the low frequency signal, which poses issues for the frequency-resolved lags, as discussed later.

In modelling, we have tested only two specific cases, considering the standard-sized disc model in combination with a simple numerical presentation of the BLR for fitting the lag-frequency spectra, while other models can simultaneously be applicable. The Corona Heated Accretion-disc Reprocessing (CHAR) model of \citet{Sun2020} has successfully described the frequency-resolved lags in NGC 5548 and Mrk 817 \citep{Chen2024}. The model posits that the disc and the corona are coupled together via magnetic fields, causing the magnetic turbulence in the corona to drive temperature fluctuations in the disc. This CHAR model can not only be applied to explain the longer lags without X-ray reprocessing or diffuse continuum from the BLR \citep{Sun2020Aquasar}. The CHAR model takes into account the MHD (magnetohydrodynamic) of the accretion disc itself, which explains the lag-frequency spectra for NGC 5548 \citep{Chen2024} unlike the disc plus the BLR model as applied here.

On the other hand, the X-ray disc reprocessing model has been shown to self-consistently reproduce the frequency-resolved lags in the AGN NGC~5548 \citep{Panagiotou2025}. However, major shortcomings have been noted when using such a model based on the lamp-post geometry---the predicted lag times are set by the physical conditions of the disc and the disc--corona geometry assumed in the model. 
%
The model predictions were found to systematically underestimate the observed lags at the lowest frequency bin, $0.012-0.025~\rm day^{-1}$. 
X-ray luminosity, coronal height, accretion rate, and disc inclination angle have substantial impact on the lags. Coronal height was constrained at a large value  $30\pm5\,r_{\rm g}$ for a black hole mass of $5\times10^7~M_{\odot}$. 
Their fit adopts the input parameters of the externally heated X-ray corona assumed in \citet{Panagiotou2022}, which emits a power-law spectrum with photon index \(\Gamma = 1.5\), 2--10\,keV luminosity \(L_{2\text{--}10\,\mathrm{keV}} = 0.0034\,L_{\mathrm{Edd}}\), and inclination \(\theta = 40^{\circ}\). The parameters that dominate the lag spectra are, by contrast, challenging to measure without very high-quality data.

In a general scenario, applying the lamppost X-ray reprocessing framework to any AGN---including NGC\,4395---raises a serious concern regarding the constraints on the black hole mass and the coronal height. Alternatively, since the key parameters have been tightly constrained by simultaneously fitting both the lag and photon spectra from X-ray observations in relativistic reverberation mapping \citep[e.g.,][]{Alston2020, Lewin2022}, one can test whether the frequency-resolved lags are described by the reprocessing model alone. This possibility can also be applied to NGC\,4395 by fitting the presented frequency-resolved lags while adopting the key parameters from the X-ray observations (Barua et al., in prep.). As noted by \citet{Panagiotou2025}, fitting the lag spectra alongside the power spectra in continuum reverberation mapping may also place useful constraints on the critical parameters for any AGN. Despite these approaches, the biggest concern remains the low frequency lags, where the BLR continuum is expected to contribute and which have been probed observationally in most studied AGNs, including NGC\,5548 and NGC\,4395 (see below). 
\citet{Beard2025} studied the power spectra of NGC\,4395 over a wide frequency range spanning \(\sim 7\) decades, and their results suggest that the optical variations seen on long timescales are not due to disc reprocessing, but are instead attributed to a second source of variability. Including physical models for both the reverberation from the disk and additional variable components are needed to draw strong conclusions.

It should be noted that, in UV/optical disc reverberation mapping, the reference light curve is itself a reprocessed light curve in the context in which it has been used in the analysis. For NGC\,4395, the lags are measured relative to the \(u_s/g\) bands from the GTC/MuSCAT3 observations, whereas for NGC\,5548 they are measured relative to the \(1158\,\text{\AA}\) band. In our adopted modelling, based on the thermal reprocessing scenario, the radial temperature profile of the disc, \(T(R) \propto R^{-3/4}\), gives rise to wavelength-dependent time delays that scale as \(\tau \propto \lambda^{4/3}\). We compute the disc response function \(\psi(t)\) without relativistic treatment. All special and general relativistic effects has, however, been included in the response function, as suggested for UV/optical thermal reverberation lags in AGN by \citet{Kammoun2019, Kammoun2021}. Such effects may also be considered when probing the disc out to larger radii: \(\sim\!1000\,R_{\mathrm{g}}\) for SMBHs, or \(\sim\!1400\text{--}1700\,R_{\mathrm{g}}\) for the IMBH in NGC\,4395, with a mass of \(\sim\!10^{4}\text{--}10^{5}\,M_{\odot}\) \citepalias{McHardy2023}. They may matter even for longer-wavelength bands emerging from the far side of the disc (i.e.\ from the torus region) at \(>\!10^{5}\,R_{\mathrm{g}}\) in SMBHs, and likewise in IMBHs \citep[e.g.\ NGC\,4395;][]{Sun2025}. Furthermore, transfer functions that encode relativistic effects based on a more complex geometric and physical treatment, for instance one that considers two X-ray sources at different coronal heights for an extended corona \citep{Hancock2023, Lucchini2023}, may be a future implementation for obtaining a self-consistent description of frequency-resolved lags. 

Despite the self-consistent description of the lag spectra provided by disc reprocessing, frequency-resolved lag modelling of the same data for NGC\,5548 \citetalias{Cackett2022} showed that the low frequency lags (\(<0.1~\mathrm{day^{-1}}\)) receive a considerable contribution from the diffuse continuum of a distant reprocessor, consistent with the broad-line region (BLR) and equivalent to the H\(\beta\) lag. This is not an isolated case: the low frequency lags of the AGN Mrk\,335 were adequately modelled by the diffuse continuum from the broad-line region (BLR), while the high frequency lags were described by the disc reprocessing model \citep{Lewin2023}. Similarly, more recent results for the super-Eddington AGN I\,Zw\,1 show that the low frequency lags arise from an additional secondary reprocessor at large radii, consistent with the BLR, while the high frequency lags are consistent with a thin disc profile and a size of \(0.61 \pm 0.37\) light-days \citep{Drewes2026}. Such measurements of distant reprocessors also lend confidence to the measurement of the BLR contribution in NGC\,4395, where we apply the same modelling as used for NGC\,5548 \citepalias{Cackett2022} and Mrk\,335 \citep{Lewin2023}.

The $u$-band excess is a common feature in the majority of AGNs studied so far. NGC\,4395 may be a possible exception, as \citetalias{McHardy2023} did not report a $u$-band excess --- the $u_s$ band lag is considerably shorter than the $g_s$ band lag. This result appears to be robust, as it is based on HiPERCAM data. The excess has also not been prominent in other AGNs \citep{Edelson2019, Kammoun2021, Kara2023}. We also note that the $u$-band excess does not appear strongly in the lag-frequency spectra of NGC\,4395, which is consistent with the time-domain results \citep{YuPan2026}, although a BLR contribution cannot be ignored in low frequency lags. However, this is not unusual in frequency-resolved lags, as the $u$-band excess did not appear strongly in NGC\,5548  \citepalias{Cackett2022}.
We further note that the lags in the lower frequency bins shown in Fig.\,\ref{lamda-lag} are plotted over $21.816$--$38.223~\mathrm{day}^{-1}$ for GTC and $1.567$--$3.276~\mathrm{day}^{-1}$ for MuSCAT3. Consequently, any substantial contribution to the observed lags from the BLR continuum would be apparent within these frequency ranges. Efforts have also been made to determine the H$\alpha$ lag in NGC~4395, yielding a range of lag values from various methods. \citet{Woo2019} determined a lag of $\sim 0.06~\mathrm{day}$ using narrow-band photometric reverberation mapping, while a tentative measurement of $<0.13~\mathrm{day}$ was obtained by \citet{Cho2021} from spectroscopic reverberation mapping. Subsequently, \citet{GuHuapeng2024} reported a lag within $\sim 0.028$--$0.063~\mathrm{day}$ based on broad-band photometric reverberation mapping using $g$- and $r$-band data from \citetalias{Montano2022} and \citetalias{McHardy2023}. The reported H$\alpha$ lags appear to closely resemble the additional lags we find in the lowest frequency bins, which arise from the BLR-like reprocessor ($<0.1~\mathrm{day}$, indicated by the two-component modelling). This additional component becomes apparent in the {\it Swift} lags at frequencies below $0.032~\rm day^{-1}$.
In the frequency bin between $0.032$ and $0.059~\rm day^{-1}$, the disc reprocessing lag from {\it Swift} (Fig.\,\ref{lamda-lag}, {\it left panel}) corresponds to a variability timescale of $\sim$17--31 days. Beyond this range ($\sim$31--59 days, corresponding to $0.017$--$0.032~\rm day^{-1}$), the lag peaks at longer values. However, given the short baseline of the light curve, the lag measured in the lowest frequency bin (which appears $\sim4$ times longer than the recovered CCF lag of \citetalias{Cameron2012} at higher frequency) is of some concern. Low frequency lags appear to remain an issue in AGN light curves. 
Such lags are subject to higher uncertainty and may not be conclusively attributed to reverberation \citep[NGC\,5548;][]{Panagiotou2025}. Alternatively, the variability timescale itself may affect the low frequency lag (see Appendix\,\ref{sec:A}).  
%
In Mrk\,335, the lag in the lowest-frequency bin was found to be noticeably longer -- by a factor of $\sim$3 to 4 than the lags observed at higher frequencies \citep{Lewin2023}. As the authors noted, this may indicate stronger contamination from the BLR or may be related to differences in the intrinsic variability of these systems at low frequencies. If the BLR continuum contaminates the low frequency lags, it could contribute to the CCF lags in the source that shows the largest discrepancy from disc reprocessing expectations to date \citep{Lewin2023}. Modelling based on higher signal-to-noise monitoring over longer campaigns, and on a larger sample of objects, would likely be advantageous for accounting for such low frequency lags.

\section{Conclusion} \label{sec:7}

Frequency-resolved lags for the dwarf Seyfert galaxy NGC\,4395 with an IMBH have been calculated in UV/Optical continuum reverberation mapping using the maximum-likelihood method -- a non standard Fourier technique employed over data from three different telescopes; ground based GTC/HiPERCAM and MuSCAT3 and spaced based {\it Swift} observations. The cross-correlation method used in NGC\,4395 definitively constrained the light travel time delay between the accretion disc and the central irradiating source (a.k.a. X-ray corona), providing absolute lag values corresponding to the CCF centroids. The frequency-resolved approach moves beyond this, allowing us to resolve lags at different timescales of variability. We find that the lags evolve with frequency, decreasing as the frequency increases. This behaviour cannot be described by disc reprocessing alone, where the low frequency lags require an additional component arising from the diffuse continuum of a BLR-like reprocessor. Including NGC\,4395, the frequency-resolved approach has been applied to a handful of targets ({\it e.g.,} \ NGC\,5548, Mrk\,335, Mrk\,817, and I\,Zw\,1) and has become an effective tool for constraining the inner emitting regions of AGN. 

\begin{acknowledgments}
SB acknowledges support from the China Postdoctoral Science Foundation General Fund (grant no. 404985), Shanghai Postdoctoral Excellence Program (grant no. 2024686), Shanghai Postdoctoral Introduction Project, China National Postdoctoral Introduction Project and National Foreign Expert Project, Ministry of Science and Technology (grant no. 20240238). MFG is supported by the National Science Foundation of China (grant 12473019), the Shanghai Pilot Program for Basic Research-Chinese Academy of Science, Shanghai Branch (JCYJ-SHFY-2021-013), the National SKA Program of China (Grant No. 2022SKA0120102), and the China Manned Space Project with No. CMS-CSST-2025-A07. This research has made use of data and software provided by the High Energy Astrophysics Science Archive Research Center (HEASARC), which is an online multi-mission archive facility of the Astrophysics Science Division at NASA/GSFC. The work was derived from observations obtained from {\it Swift} XRT and UVOT, {HiPERCAM on the 10.4m GTC} and MuSCAT3 camera on the Faulkes Telescope North at Haleakala Observatory.
\end{acknowledgments}

%

\vspace{5mm}
\facilities{Swift: XRT/UVOT, GTC: 10.4m HiPERCAM, MuSCAT3}


\software{Astropy \citep{2013A&A...558A..33A,2018AJ....156..123A}, 
          Lmfit,
          NumPy,
          SciPy,}



\appendix

\section{\bf Variability timescale may affect the observed lag } \label{sec:A}

\begin{figure}[h!]
\centering
\includegraphics[width=0.45\textwidth]{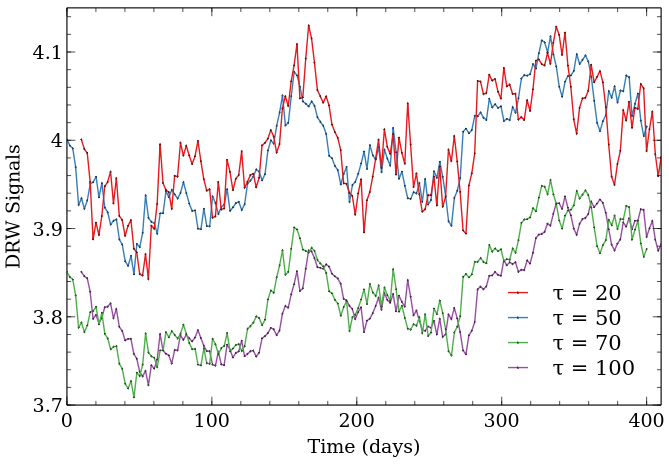}
\includegraphics[width=0.4\textwidth]{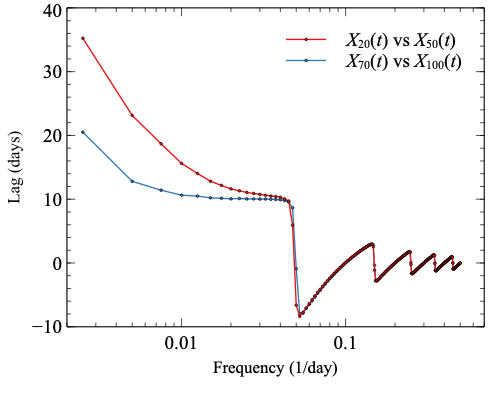}
\caption{{\it Left panel:} simulated light curves for the damping timescales of 20, 50, 70, and 100 days. The light curves of $\tau$ = 50 and $\tau=100$ days are shifted by 10 days with respect to the light curves of $\tau$ = 20 and $\tau=70$ days, respectively. {\it Right panel:} Frequency-resolved lags in two light curve pairs, ($X_{20}(t)$,  $X_{50}(t+10)$) and ($X_{70}(t)$, $X_{100}(t+10)$).}
\label{drq_lc_lag}
\end{figure}

\begin{figure}[h!]
\centering
\includegraphics[width=0.35\textwidth]{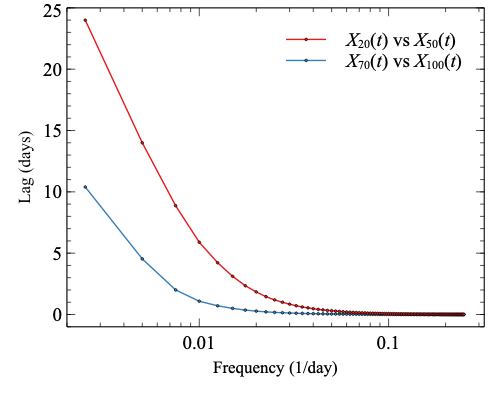}
\caption{Lag spectra calculated between two light curve pairs: (\(X_{20}(t)\), \(X_{50}(t+0)\)) (blue) and (\(X_{70}(t)\), \(X_{100}(t+0)\)) (red), with no additional delay introduced. The light curves with \(\tau = 50\) and \(\tau = 100\) days have 1-day cadence and are shifted by 0-day relative to the light curves with \(\tau = 20\) and \(\tau = 70\) days, which have 2-day cadence.}
\label{drq_lc_lag_2}
\end{figure}

In the paper, we have focused on interpreting lags due to reverberation,  but alternative models of variability can also lead to lags. For instance, the UV and optical emission regions are perturbed by the same physical process and respond with different timescales. These timescales are also the variability timescales of UV or optical emission. One would expect that UV respond faster than optical because the variability timescale of the former is shorter than the latter \citep{MacLeod2010}. This would naturally introduce a time lag that equals the difference between the UV variability timescale and the optical one at the low frequency domain. We can illustrate this idea by considering two Ornstein–Uhlenbeck (O-U) processes (a.k.a. Damped Random Walk (DRW)) which are driven by the same white noise but with different damping timescales. On timescales much smaller than the damping timescales, the variability of the OU process is suppressed; hence, the damping timescale also resembles the response timescale to the white noise. 
Two DRW light curves are generated as outlined in \citet{Kelly2009} using equation (\ref{eq1}) \citep[{\it e.g., \rm}][]{brockwell2002}. 
%
We use the Python implementation of the \texttt{astroML} package\footnote[6]{\url{https://www.astroml.org/modules/generated/astroML.time_series.generate_damped_RW}} to extract different variability patterns. The DRW process is defined by two primary parameters: the characteristic damping timescale in days (\(\tau \)) and the asymptotic root-mean-square (RMS) variability amplitude (\(\sigma \)). Here, we simulate two pairs of light curves (or DRW signals) for a total duration of 410 days and with a 1-day cadence. The DRW signals are built with different damping timescales, respectively, 20, 50, 70, and 100 days (see Fig.\,\ref{drq_lc_lag}, {\it left panel}), which corresponds to their variability timescales. So that the light curves are tightly correlated, they are generated for the same random state. We represent the pairs of DRW signals as a function of time: ($X_{20}(t)$,  $X_{50}(t)$) and ($X_{70}(t)$, $X_{100}(t)$). One light curve of each pair is shifted by 10 days, resulting in two new sets ($X_{20}(t)$,  $X_{50}(t+10)$) and ($X_{70}(t)$, $X_{100}(t+10)$). Next, we compute frequency-resolved time lags between the light curves of each pair presented in the right panel of Fig.~\ref{drq_lc_lag}, which indicate that the low frequency lag measurements differ because of the different damping timescales, 
that is, because of the different variability, and that low frequency lags appear to be longer than the 10-day lag added between the light curves. Furthermore, we calculate lag-frequency spectra between these two light curve pairs with different cadences (i.e.\ the lag between light curves of 1-day and 2-day cadence) and without adding any additional lag time between them, meaning that they have not been shifted by any time interval. The resulting lag versus frequency is shown in Fig.~\ref{drq_lc_lag_2}, in which the high frequency range is reduced by the higher cadence (2-day), limiting it to \(0.25~\mathrm{day^{-1}}\). We still see that low frequency lags appear even when the light curves have zero lag added between them. However, the simulations presented here are for demonstrative purposes only -- the longer lags at low frequency may also be attributed to other causes (see Section \ref{sec:7}), while another method of producing the artificial light curve does not show such lags (see the following).

\begin{equation}
    dX = - \frac{1}{\tau} X(t) dt + \sigma \sqrt{dt}\epsilon(t) +bdt
    \label{eq1}
\end{equation}
where the process $X(t)$ has a damping timescale of $\tau$, and the white noise process $\epsilon(t)$ has a zero mean and a variance of 1.

\begin{figure}[h!]
\centering
\includegraphics[width=0.4\textwidth]{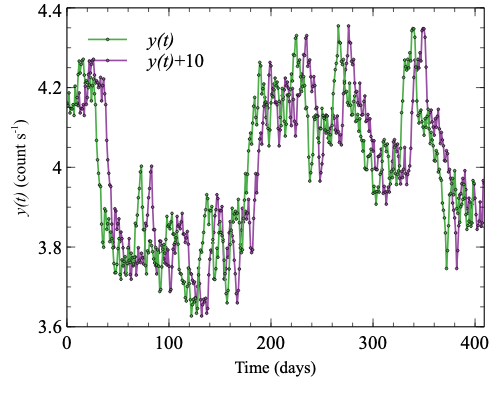}
\includegraphics[width=0.4\textwidth]{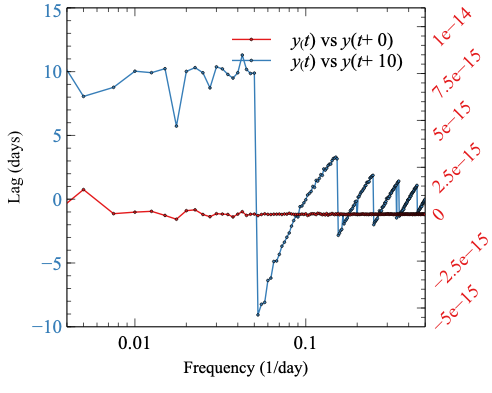}
\caption{{\it Left panel:} simulated light curves using \citet{Timmer1995} algorithm. The pair of light curves are created with one shifted by 10 days ({\it y(t+0), y(t+10)}. {\it Right panel:} Frequency-resolved lags in the light curve pair, ({\it y(t+0), y(t+0)} and {\it y(t+0), y(t+10)} (see text).}
\label{Timmer_Koeing_lag}
\end{figure}

\vspace{-0.2cm}
It should also be noted further that we do not recover the low frequency lags described above when using light curves generated with the \citet{Timmer1995} method, whereas in the procedure above, light curves with different damping timescales---even with zero time delay added between them---do show lags at low frequency. Two \citet{Timmer1995} light curves are generated for a power-law index of 2, and a 10-day lag is added between them (see Fig.~\ref{Timmer_Koeing_lag}, left panel). We first compute frequency-resolved lags between the two identical light curves (with no lag added; \(y(t+0), y(t+0)\)), for which the absence of any low frequency lags is seen. Next, we compute the lags between the first light curve and the second light curve, to which a 10-day lag has been added (\(y(t+0), y(t+10)\)); this shows a 10-day lag up to a certain cutoff frequency, but no such lowfrequency lag (greater than 10 days) appears (see Fig.~\ref{Timmer_Koeing_lag}, right panel).


\bibliography{sample701}{}

@ARTICLE{Shakura1973,
       author = {{Shakura}, N.~I. and {Sunyaev}, R.~A.},
        title = "{Black holes in binary systems. Observational appearance.}",
      journal = {\aap},
         year = 1973,
        month = jan,
       volume = {24},
        pages = {337-355},
       adsurl = {https://ui.adsabs.harvard.edu/abs/1973A&A....24..337S}
}

@ARTICLE{Fausnaugh2016,
       author = {{Fausnaugh}, M.~M. and {Denney}, K.~D. and {Barth}, A.~J. and {Bentz}, M.~C. and {Bottorff}, M.~C. and {Carini}, M.~T. and {Croxall}, K.~V. and {De Rosa}, G. and {Goad}, M.~R. and {Horne}, Keith and {Joner}, M.~D. and {Kaspi}, S. and {Kim}, M. and {Klimanov}, S.~A. and {Kochanek}, C.~S. and {Leonard}, D.~C. and {Netzer}, H. and {Peterson}, B.~M. and {Schn{\"u}lle}, K. and {Sergeev}, S.~G. and {Vestergaard}, M. and {Zheng}, W. -K. and {Zu}, Y. and {Anderson}, M.~D. and {Ar{\'e}valo}, P. and {Bazhaw}, C. and {Borman}, G.~A. and {Boroson}, T.~A. and {Brandt}, W.~N. and {Breeveld}, A.~A. and {Brewer}, B.~J. and {Cackett}, E.~M. and {Crenshaw}, D.~M. and {Dalla Bont{\`a}}, E. and {De Lorenzo-C{\'a}ceres}, A. and {Dietrich}, M. and {Edelson}, R. and {Efimova}, N.~V. and {Ely}, J. and {Evans}, P.~A. and {Filippenko}, A.~V. and {Flatland}, K. and {Gehrels}, N. and {Geier}, S. and {Gelbord}, J.~M. and {Gonzalez}, L. and {Gorjian}, V. and {Grier}, C.~J. and {Grupe}, D. and {Hall}, P.~B. and {Hicks}, S. and {Horenstein}, D. and {Hutchison}, T. and {Im}, M. and {Jensen}, J.~J. and {Jones}, J. and {Kaastra}, J. and {Kelly}, B.~C. and {Kennea}, J.~A. and {Kim}, S.~C. and {Korista}, K.~T. and {Kriss}, G.~A. and {Lee}, J.~C. and {Lira}, P. and {MacInnis}, F. and {Manne-Nicholas}, E.~R. and {Mathur}, S. and {McHardy}, I.~M. and {Montouri}, C. and {Musso}, R. and {Nazarov}, S.~V. and {Norris}, R.~P. and {Nousek}, J.~A. and {Okhmat}, D.~N. and {Pancoast}, A. and {Papadakis}, I. and {Parks}, J.~R. and {Pei}, L. and {Pogge}, R.~W. and {Pott}, J. -U. and {Rafter}, S.~E. and {Rix}, H. -W. and {Saylor}, D.~A. and {Schimoia}, J.~S. and {Siegel}, M. and {Spencer}, M. and {Starkey}, D. and {Sung}, H. -I. and {Teems}, K.~G. and {Treu}, T. and {Turner}, C.~S. and {Uttley}, P. and {Villforth}, C. and {Weiss}, Y. and {Woo}, J. -H. and {Yan}, H. and {Young}, S.},
        title = "{Space Telescope and Optical Reverberation Mapping Project. III. Optical Continuum Emission and Broadband Time Delays in NGC 5548}",
      journal = {\apj},
         year = 2016,
        month = apr,
       volume = {821},
       number = {1},
          eid = {56},
        pages = {56},
          doi = {10.3847/0004-637X/821/1/56},
archivePrefix = {arXiv},
       eprint = {1510.05648},
 primaryClass = {astro-ph.GA},
       adsurl = {https://ui.adsabs.harvard.edu/abs/2016ApJ...821...56F}
}

@ARTICLE{Edelson2017,
       author = {{Edelson}, R. and {Gelbord}, J. and {Cackett}, E. and {Connolly}, S. and {Done}, C. and {Fausnaugh}, M. and {Gardner}, E. and {Gehrels}, N. and {Goad}, M. and {Horne}, K. and {McHardy}, I. and {Peterson}, B.~M. and {Vaughan}, S. and {Vestergaard}, M. and {Breeveld}, A. and {Barth}, A.~J. and {Bentz}, M. and {Bottorff}, M. and {Brandt}, W.~N. and {Crawford}, S.~M. and {Dalla Bont{\`a}}, E. and {Emmanoulopoulos}, D. and {Evans}, P. and {Figuera Jaimes}, R. and {Filippenko}, A.~V. and {Ferland}, G. and {Grupe}, D. and {Joner}, M. and {Kennea}, J. and {Korista}, K.~T. and {Krimm}, H.~A. and {Kriss}, G. and {Leonard}, D.~C. and {Mathur}, S. and {Netzer}, H. and {Nousek}, J. and {Page}, K. and {Romero-Colmenero}, E. and {Siegel}, M. and {Starkey}, D.~A. and {Treu}, T. and {Vogler}, H.~A. and {Winkler}, H. and {Zheng}, W.},
        title = "{Swift Monitoring of NGC 4151: Evidence for a Second X-Ray/UV Reprocessing}",
      journal = {\apj},
         year = 2017,
        month = may,
       volume = {840},
       number = {1},
          eid = {41},
        pages = {41},
          doi = {10.3847/1538-4357/aa6890},
archivePrefix = {arXiv},
       eprint = {1703.06901},
 primaryClass = {astro-ph.HE},
       adsurl = {https://ui.adsabs.harvard.edu/abs/2017ApJ...840...41E}
}

@ARTICLE{Netzer2022,
       author = {{Netzer}, Hagai},
        title = "{Continuum reverberation mapping and a new lag-luminosity relationship for AGN}",
      journal = {\mnras},
         year = 2022,
        month = jan,
       volume = {509},
       number = {2},
        pages = {2637-2646},
          doi = {10.1093/mnras/stab3133},
archivePrefix = {arXiv},
       eprint = {2110.05512},
 primaryClass = {astro-ph.GA},
       adsurl = {https://ui.adsabs.harvard.edu/abs/2022MNRAS.509.2637N}
}

@ARTICLE{Dhillon2021,
       author = {{Dhillon}, V.~S. and {Bezawada}, N. and {Black}, M. and {Dixon}, S.~D. and {Gamble}, T. and {Gao}, X. and {Henry}, D.~M. and {Kerry}, P. and {Littlefair}, S.~P. and {Lunney}, D.~W. and {Marsh}, T.~R. and {Miller}, C. and {Parsons}, S.~G. and {Ashley}, R.~P. and {Breedt}, E. and {Brown}, A. and {Dyer}, M.~J. and {Green}, M.~J. and {Pelisoli}, I. and {Sahman}, D.~I. and {Wild}, J. and {Ives}, D.~J. and {Mehrgan}, L. and {Stegmeier}, J. and {Dubbeldam}, C.~M. and {Morris}, T.~J. and {Osborn}, J. and {Wilson}, R.~W. and {Casares}, J. and {Mu{\~n}oz-Darias}, T. and {Pall{\'e}}, E. and {Rodr{\'\i}guez-Gil}, P. and {Shahbaz}, T. and {Torres}, M.~A.~P. and {de Ugarte Postigo}, A. and {Cabrera-Lavers}, A. and {Corradi}, R.~L.~M. and {Dom{\'\i}nguez}, R.~D. and {Garc{\'\i}a-Alvarez}, D.},
        title = "{HiPERCAM: a quintuple-beam, high-speed optical imager on the 10.4-m Gran Telescopio Canarias}",
      journal = {\mnras},
         year = 2021,
        month = oct,
       volume = {507},
       number = {1},
        pages = {350-366},
          doi = {10.1093/mnras/stab2130},
archivePrefix = {arXiv},
       eprint = {2107.10124},
 primaryClass = {astro-ph.IM},
       adsurl = {https://ui.adsabs.harvard.edu/abs/2021MNRAS.507..350D}
}

@INPROCEEDINGS{Narita2020,
       author = {{Narita}, Norio and {Fukui}, Akihiko and {Yamamuro}, Tomoyasu and {Harbeck}, Daniel and {Bowman}, Mark and {Elphick}, Mark and {Nation}, Jon and {Armstrong}, J.~D. and {Han}, Jacqueline and {Abe}, Shunichi and {Ikoma}, Masahiro and {Isogai}, Keisuke and {Kawauchi}, Kiyoe and {Kurita}, Seiya and {Kusakabe}, Nobuhiko and {de Leon}, Jerome and {Livingston}, John and {Mori}, Mayuko and {Nishiumi}, Taku and {Tamura}, Motohide and {Watanabe}, Noriharu and {Volgenau}, Nikolaus and {Heinrich-Josties}, Elisabeth and {Foale}, Steve and {Daily}, Matt and {McCully}, Curtis and {Kirby}, Annie and {Smith}, Cary and {Haworth}, Brian and {Conway}, Patrick and {Storrie-Lombardi}, Lisa and {Rosing}, Wayne and {Chatelain}, Joey and {Bachelet}, Etienne and {Johnson}, Marshall and {Rabus}, Markus},
        title = "{MuSCAT3: a 4-color simultaneous camera for the 2m Faulkes Telescope North}",
    booktitle = {Ground-based and Airborne Instrumentation for Astronomy VIII},
         year = 2020,
       editor = {{Evans}, Christopher J. and {Bryant}, Julia J. and {Motohara}, Kentaro},
       series = {Society of Photo-Optical Instrumentation Engineers (SPIE) Conference Series},
       volume = {11447},
        month = dec,
          eid = {114475K},
        pages = {114475K},
          doi = {10.1117/12.2559947},
       adsurl = {https://ui.adsabs.harvard.edu/abs/2020SPIE11447E..5KN}
}

@ARTICLE{Brown2013,
       author = {{Brown}, T.~M. and {Baliber}, N. and {Bianco}, F.~B. and {Bowman}, M. and {Burleson}, B. and {Conway}, P. and {Crellin}, M. and {Depagne}, {\'E}. and {De Vera}, J. and {Dilday}, B. and {Dragomir}, D. and {Dubberley}, M. and {Eastman}, J.~D. and {Elphick}, M. and {Falarski}, M. and {Foale}, S. and {Ford}, M. and {Fulton}, B.~J. and {Garza}, J. and {Gomez}, E.~L. and {Graham}, M. and {Greene}, R. and {Haldeman}, B. and {Hawkins}, E. and {Haworth}, B. and {Haynes}, R. and {Hidas}, M. and {Hjelstrom}, A.~E. and {Howell}, D.~A. and {Hygelund}, J. and {Lister}, T.~A. and {Lobdill}, R. and {Martinez}, J. and {Mullins}, D.~S. and {Norbury}, M. and {Parrent}, J. and {Paulson}, R. and {Petry}, D.~L. and {Pickles}, A. and {Posner}, V. and {Rosing}, W.~E. and {Ross}, R. and {Sand}, D.~J. and {Saunders}, E.~S. and {Shobbrook}, J. and {Shporer}, A. and {Street}, R.~A. and {Thomas}, D. and {Tsapras}, Y. and {Tufts}, J.~R. and {Valenti}, S. and {Vander Horst}, K. and {Walker}, Z. and {White}, G. and {Willis}, M.},
        title = "{Las Cumbres Observatory Global Telescope Network}",
      journal = {\pasp},
         year = 2013,
        month = sep,
       volume = {125},
       number = {931},
        pages = {1031},
          doi = {10.1086/673168},
archivePrefix = {arXiv},
       eprint = {1305.2437},
 primaryClass = {astro-ph.IM},
       adsurl = {https://ui.adsabs.harvard.edu/abs/2013PASP..125.1031B}
}

@ARTICLE{Blandford1982,
       author = {{Blandford}, R.~D. and {McKee}, C.~F.},
        title = "{Reverberation mapping of the emission line regions of Seyfert galaxies and quasars.}",
      journal = {\apj},
         year = 1982,
        month = apr,
       volume = {255},
        pages = {419-439},
          doi = {10.1086/159843},
       adsurl = {https://ui.adsabs.harvard.edu/abs/1982ApJ...255..419B}
}

@ARTICLE{Cackett2021,
       author = {{Cackett}, Edward M. and {Bentz}, Misty C. and {Kara}, Erin},
        title = "{Reverberation mapping of active galactic nuclei: from X-ray corona to dusty torus}",
      journal = {iScience},
         year = 2021,
        month = jun,
       volume = {24},
       number = {6},
        pages = {102557},
          doi = {10.1016/j.isci.2021.102557},
archivePrefix = {arXiv},
       eprint = {2105.06926},
 primaryClass = {astro-ph.GA},
       adsurl = {https://ui.adsabs.harvard.edu/abs/2021iSci...24j2557C}
}

@ARTICLE{Netzer2015,
       author = {{Netzer}, Hagai},
        title = "{Revisiting the Unified Model of Active Galactic Nuclei}",
      journal = {\araa},
         year = 2015,
        month = aug,
       volume = {53},
        pages = {365-408},
          doi = {10.1146/annurev-astro-082214-122302},
archivePrefix = {arXiv},
       eprint = {1505.00811},
 primaryClass = {astro-ph.GA},
       adsurl = {https://ui.adsabs.harvard.edu/abs/2015ARA&A..53..365N}
}

@ARTICLE{Collier1998,
       author = {{Collier}, S.~J. and {Horne}, Keith and {Kaspi}, S. and {Netzer}, H. and {Peterson}, B.~M. and {Wanders}, I. and {Alexander}, T. and {Bertram}, R. and {Comastri}, A. and {Gaskell}, C.~M. and {Malkov}, Yu. F. and {Maoz}, D. and {Mignoli}, M. and {Pogge}, R.~W. and {Pronik}, V.~I. and {Sergeev}, S.~G. and {Snedden}, S. and {Stirpe}, G.~M. and {Bochkarev}, N.~G. and {Burenkov}, A.~N. and {Shapovalova}, A.~I. and {Wagner}, R.~M.},
        title = "{Steps toward Determination of the Size and Structure of the Broad-Line Region in Active Galactic Nuclei. XIV. Intensive Optical Spectrophotometric Observations of NGC 7469}",
      journal = {\apj},
         year = 1998,
        month = jun,
       volume = {500},
       number = {1},
        pages = {162-172},
          doi = {10.1086/305720},
       adsurl = {https://ui.adsabs.harvard.edu/abs/1998ApJ...500..162C}
}

@ARTICLE{Sergeev2005,
       author = {{Sergeev}, S.~G. and {Doroshenko}, V.~T. and {Golubinskiy}, Yu. V. and {Merkulova}, N.~I. and {Sergeeva}, E.~A.},
        title = "{Lag-Luminosity Relationship for Interband Lags between Variations in B, V, R, and I Bands in Active Galactic Nuclei}",
      journal = {\apj},
         year = 2005,
        month = mar,
       volume = {622},
       number = {1},
        pages = {129-135},
          doi = {10.1086/427820},
       adsurl = {https://ui.adsabs.harvard.edu/abs/2005ApJ...622..129S}
}

@ARTICLE{Shappee2014,
       author = {{Shappee}, B.~J. and {Prieto}, J.~L. and {Grupe}, D. and {Kochanek}, C.~S. and {Stanek}, K.~Z. and {De Rosa}, G. and {Mathur}, S. and {Zu}, Y. and {Peterson}, B.~M. and {Pogge}, R.~W. and {Komossa}, S. and {Im}, M. and {Jencson}, J. and {Holoien}, T.~W. -S. and {Basu}, U. and {Beacom}, J.~F. and {Szczygie{\l}}, D.~M. and {Brimacombe}, J. and {Adams}, S. and {Campillay}, A. and {Choi}, C. and {Contreras}, C. and {Dietrich}, M. and {Dubberley}, M. and {Elphick}, M. and {Foale}, S. and {Giustini}, M. and {Gonzalez}, C. and {Hawkins}, E. and {Howell}, D.~A. and {Hsiao}, E.~Y. and {Koss}, M. and {Leighly}, K.~M. and {Morrell}, N. and {Mudd}, D. and {Mullins}, D. and {Nugent}, J.~M. and {Parrent}, J. and {Phillips}, M.~M. and {Pojmanski}, G. and {Rosing}, W. and {Ross}, R. and {Sand}, D. and {Terndrup}, D.~M. and {Valenti}, S. and {Walker}, Z. and {Yoon}, Y.},
        title = "{The Man behind the Curtain: X-Rays Drive the UV through NIR Variability in the 2013 Active Galactic Nucleus Outburst in NGC 2617}",
      journal = {\apj},
         year = 2014,
        month = jun,
       volume = {788},
       number = {1},
          eid = {48},
        pages = {48},
          doi = {10.1088/0004-637X/788/1/48},
archivePrefix = {arXiv},
       eprint = {1310.2241},
 primaryClass = {astro-ph.HE},
       adsurl = {https://ui.adsabs.harvard.edu/abs/2014ApJ...788...48S}
}

@ARTICLE{McHardy2014,
       author = {{McHardy}, I.~M. and {Cameron}, D.~T. and {Dwelly}, T. and {Connolly}, S. and {Lira}, P. and {Emmanoulopoulos}, D. and {Gelbord}, J. and {Breedt}, E. and {Arevalo}, P. and {Uttley}, P.},
        title = "{Swift monitoring of NGC 5548: X-ray reprocessing and short-term UV/optical variability}",
      journal = {\mnras},
         year = 2014,
        month = oct,
       volume = {444},
       number = {2},
        pages = {1469-1474},
          doi = {10.1093/mnras/stu1636},
archivePrefix = {arXiv},
       eprint = {1407.6361},
 primaryClass = {astro-ph.HE},
       adsurl = {https://ui.adsabs.harvard.edu/abs/2014MNRAS.444.1469M}
}

@ARTICLE{McHardy2016,
       author = {{McHardy}, I.~M. and {Connolly}, S.~D. and {Peterson}, B.~M. and {Bieryla}, A. and {Chand}, H. and {Elvis}, M.~S. and {Emmanoulopoulos}, D. and {Falco}, E. and {Gandhi}, P. and {Kaspi}, S. and {Latham}, D. and {Lira}, P. and {McCully}, C. and {Netzer}, H. and {Uemura}, M.},
        title = "{The origin of UV-optical variability in AGN and test of disc models: XMM-Newton and ground-based observations of NGC 4395}",
      journal = {Astronomische Nachrichten},
         year = 2016,
        month = may,
       volume = {337},
       number = {4-5},
        pages = {500},
          doi = {10.1002/asna.201612337},
archivePrefix = {arXiv},
       eprint = {1601.00215},
 primaryClass = {astro-ph.GA},
       adsurl = {https://ui.adsabs.harvard.edu/abs/2016AN....337..500M}
}

@ARTICLE{Edelson2015,
       author = {{Edelson}, R. and {Gelbord}, J.~M. and {Horne}, K. and {McHardy}, I.~M. and {Peterson}, B.~M. and {Ar{\'e}valo}, P. and {Breeveld}, A.~A. and {De Rosa}, G. and {Evans}, P.~A. and {Goad}, M.~R. and {Kriss}, G.~A. and {Brandt}, W.~N. and {Gehrels}, N. and {Grupe}, D. and {Kennea}, J.~A. and {Kochanek}, C.~S. and {Nousek}, J.~A. and {Papadakis}, I. and {Siegel}, M. and {Starkey}, D. and {Uttley}, P. and {Vaughan}, S. and {Young}, S. and {Barth}, A.~J. and {Bentz}, M.~C. and {Brewer}, B.~J. and {Crenshaw}, D.~M. and {Dalla Bont{\`a}}, E. and {De Lorenzo-C{\'a}ceres}, A. and {Denney}, K.~D. and {Dietrich}, M. and {Ely}, J. and {Fausnaugh}, M.~M. and {Grier}, C.~J. and {Hall}, P.~B. and {Kaastra}, J. and {Kelly}, B.~C. and {Korista}, K.~T. and {Lira}, P. and {Mathur}, S. and {Netzer}, H. and {Pancoast}, A. and {Pei}, L. and {Pogge}, R.~W. and {Schimoia}, J.~S. and {Treu}, T. and {Vestergaard}, M. and {Villforth}, C. and {Yan}, H. and {Zu}, Y.},
        title = "{Space Telescope and Optical Reverberation Mapping Project. II. Swift and HST Reverberation Mapping of the Accretion Disk of NGC 5548}",
      journal = {\apj},
         year = 2015,
        month = jun,
       volume = {806},
       number = {1},
          eid = {129},
        pages = {129},
          doi = {10.1088/0004-637X/806/1/129},
archivePrefix = {arXiv},
       eprint = {1501.05951},
 primaryClass = {astro-ph.GA},
       adsurl = {https://ui.adsabs.harvard.edu/abs/2015ApJ...806..129E}
}

@ARTICLE{Vincentelli2021,
       author = {{Vincentelli}, F.~M. and {McHardy}, I. and {Cackett}, E.~M. and {Barth}, A.~J. and {Horne}, K. and {Goad}, M. and {Korista}, K. and {Gelbord}, J. and {Brandt}, W. and {Edelson}, R. and {Miller}, J.~A. and {Pahari}, M. and {Peterson}, B.~M. and {Schmidt}, T. and {Baldi}, R.~D. and {Breedt}, E. and {Hern{\'a}ndez Santisteban}, J.~V. and {Romero-Colmenero}, E. and {Ward}, M. and {Williams}, D.~R.~A.},
        title = "{On the multiwavelength variability of Mrk 110: two components acting at different time-scales}",
      journal = {\mnras},
         year = 2021,
        month = jul,
       volume = {504},
       number = {3},
        pages = {4337-4353},
          doi = {10.1093/mnras/stab1033},
archivePrefix = {arXiv},
       eprint = {2104.04530},
 primaryClass = {astro-ph.HE},
       adsurl = {https://ui.adsabs.harvard.edu/abs/2021MNRAS.504.4337V}
}

@ARTICLE{Cackett2018,
       author = {{Cackett}, Edward M. and {Chiang}, Chia-Ying and {McHardy}, Ian and {Edelson}, Rick and {Goad}, Michael R. and {Horne}, Keith and {Korista}, Kirk T.},
        title = "{Accretion Disk Reverberation with Hubble Space Telescope Observations of NGC 4593: Evidence for Diffuse Continuum Lags}",
      journal = {\apj},
         year = 2018,
        month = apr,
       volume = {857},
       number = {1},
          eid = {53},
        pages = {53},
          doi = {10.3847/1538-4357/aab4f7},
archivePrefix = {arXiv},
       eprint = {1712.04025},
 primaryClass = {astro-ph.HE},
       adsurl = {https://ui.adsabs.harvard.edu/abs/2018ApJ...857...53C}
}

@ARTICLE{McHardy2018,
       author = {{McHardy}, I.~M. and {Connolly}, S.~D. and {Horne}, K. and {Cackett}, E.~M. and {Gelbord}, J. and {Peterson}, B.~M. and {Pahari}, M. and {Gehrels}, N. and {Goad}, M. and {Lira}, P. and {Arevalo}, P. and {Baldi}, R.~D. and {Brandt}, N. and {Breedt}, E. and {Chand}, H. and {Dewangan}, G. and {Done}, C. and {Elvis}, M. and {Emmanoulopoulos}, D. and {Fausnaugh}, M.~M. and {Kaspi}, S. and {Kochanek}, C.~S. and {Korista}, K. and {Papadakis}, I.~E. and {Rao}, A.~R. and {Uttley}, P. and {Vestergaard}, M. and {Ward}, M.~J.},
        title = "{X-ray/UV/optical variability of NGC 4593 with Swift: reprocessing of X-rays by an extended reprocessor}",
      journal = {\mnras},
         year = 2018,
        month = nov,
       volume = {480},
       number = {3},
        pages = {2881-2897},
          doi = {10.1093/mnras/sty1983},
archivePrefix = {arXiv},
       eprint = {1712.04852},
 primaryClass = {astro-ph.HE},
       adsurl = {https://ui.adsabs.harvard.edu/abs/2018MNRAS.480.2881M}
}

@ARTICLE{Cackett2020,
       author = {{Cackett}, Edward M. and {Gelbord}, Jonathan and {Li}, Yan-Rong and {Horne}, Keith and {Wang}, Jian-Min and {Barth}, Aaron J. and {Bai}, Jin-Ming and {Bian}, Wei-Hao and {Carroll}, Russell W. and {Du}, Pu and {Edelson}, Rick and {Goad}, Michael R. and {Ho}, Luis C. and {Hu}, Chen and {Khatu}, Viraja C. and {Luo}, Bin and {Miller}, Jake and {Yuan}, Ye-Fei},
        title = "{Supermassive Black Holes with High Accretion Rates in Active Galactic Nuclei. XI. Accretion Disk Reverberation Mapping of Mrk 142}",
      journal = {\apj},
         year = 2020,
        month = jun,
       volume = {896},
       number = {1},
          eid = {1},
        pages = {1},
          doi = {10.3847/1538-4357/ab91b5},
archivePrefix = {arXiv},
       eprint = {2005.03685},
 primaryClass = {astro-ph.HE},
       adsurl = {https://ui.adsabs.harvard.edu/abs/2020ApJ...896....1C}
}

@ARTICLE{Korista2001,
       author = {{Korista}, Kirk T. and {Goad}, Michael R.},
        title = "{The Variable Diffuse Continuum Emission of Broad-Line Clouds}",
      journal = {\apj},
         year = 2001,
        month = jun,
       volume = {553},
       number = {2},
        pages = {695-708},
          doi = {10.1086/320964},
archivePrefix = {arXiv},
       eprint = {astro-ph/0101117},
 primaryClass = {astro-ph},
       adsurl = {https://ui.adsabs.harvard.edu/abs/2001ApJ...553..695K}
}

@ARTICLE{Korista2019,
       author = {{Korista}, K.~T. and {Goad}, M.~R.},
        title = "{Quantifying the impact of variable BLR diffuse continuum contributions on measured continuum interband delays}",
      journal = {\mnras},
         year = 2019,
        month = nov,
       volume = {489},
       number = {4},
        pages = {5284-5300},
          doi = {10.1093/mnras/stz2330},
archivePrefix = {arXiv},
       eprint = {1908.07757},
 primaryClass = {astro-ph.GA},
       adsurl = {https://ui.adsabs.harvard.edu/abs/2019MNRAS.489.5284K}
}

@ARTICLE{HernndezSantisteban2020,
       author = {{Hern{\'a}ndez Santisteban}, J.~V. and {Edelson}, R. and {Horne}, K. and {Gelbord}, J.~M. and {Barth}, A.~J. and {Cackett}, E.~M. and {Goad}, M.~R. and {Netzer}, H. and {Starkey}, D. and {Uttley}, P. and {Brandt}, W.~N. and {Korista}, K. and {Lohfink}, A.~M. and {Onken}, C.~A. and {Page}, K.~L. and {Siegel}, M. and {Vestergaard}, M. and {Bisogni}, S. and {Breeveld}, A.~A. and {Cenko}, S.~B. and {Dalla Bont{\`a}}, E. and {Evans}, P.~A. and {Ferland}, G. and {Gonzalez-Buitrago}, D.~H. and {Grupe}, D. and {Joner}, M.~D. and {Kriss}, G. and {LaPorte}, S.~J. and {Mathur}, S. and {Marshall}, F. and {Mehdipour}, M. and {Mudd}, D. and {Peterson}, B.~M. and {Schmidt}, T. and {Vaughan}, S. and {Valenti}, S.},
        title = "{Intensive disc-reverberation mapping of Fairall 9: first year of Swift and LCO monitoring}",
      journal = {\mnras},
         year = 2020,
        month = nov,
       volume = {498},
       number = {4},
        pages = {5399-5416},
          doi = {10.1093/mnras/staa2365},
archivePrefix = {arXiv},
       eprint = {2008.02134},
 primaryClass = {astro-ph.GA},
       adsurl = {https://ui.adsabs.harvard.edu/abs/2020MNRAS.498.5399H}
}

@ARTICLE{Pahari2020,
       author = {{Pahari}, Mayukh and {McHardy}, I.~M. and {Vincentelli}, Federico and {Cackett}, Edward and {Peterson}, Bradley M. and {Goad}, Mike and {G{\"u}ltekin}, Kayhan and {Horne}, Keith},
        title = "{Evidence for variability time-scale-dependent UV/X-ray delay in Seyfert 1 AGN NGC 7469}",
      journal = {\mnras},
         year = 2020,
        month = may,
       volume = {494},
       number = {3},
        pages = {4057-4068},
          doi = {10.1093/mnras/staa1055},
archivePrefix = {arXiv},
       eprint = {2004.07901},
 primaryClass = {astro-ph.HE},
       adsurl = {https://ui.adsabs.harvard.edu/abs/2020MNRAS.494.4057P}
}

@ARTICLE{Lewin2024,
       author = {{Lewin}, Collin and {Kara}, Erin and {Barth}, Aaron J. and {Cackett}, Edward M. and {De Rosa}, Gisella and {Homayouni}, Yasaman and {Horne}, Keith and {Kriss}, Gerard A. and {Landt}, Hermine and {Gelbord}, Jonathan and {Montano}, John and {Arav}, Nahum and {Bentz}, Misty C. and {Boizelle}, Benjamin D. and {Dalla Bont{\`a}}, Elena and {Brotherton}, Michael S. and {Dehghanian}, Maryam and {Ferland}, Gary J. and {Fian}, Carina and {Goad}, Michael R. and {Hern{\'a}ndez Santisteban}, Juan V. and {Ili{\'c}}, Dragana and {Kaastra}, Jelle and {Kaspi}, Shai and {Korista}, Kirk T. and {Kosec}, Peter and {Kova{\v{c}}evi{\'c}}, Andjelka and {Mehdipour}, Missagh and {Miller}, Jake A. and {Netzer}, Hagai and {Neustadt}, Jack M.~M. and {Panagiotou}, Christos and {Partington}, Ethan R. and {Popovi{\'c}}, Luka {\v{C}}. and {Sanmartim}, David and {Vestergaard}, Marianne and {Ward}, Martin J. and {Zaidouni}, Fatima},
        title = "{AGN STORM 2. VII. A Frequency-resolved Map of the Accretion Disk in Mrk 817: Simultaneous X-Ray Reverberation and UVOIR Disk Reprocessing Time Lags}",
      journal = {\apj},
         year = 2024,
        month = oct,
       volume = {974},
       number = {2},
          eid = {271},
        pages = {271},
          doi = {10.3847/1538-4357/ad6b08},
archivePrefix = {arXiv},
       eprint = {2409.09115},
 primaryClass = {astro-ph.HE},
       adsurl = {https://ui.adsabs.harvard.edu/abs/2024ApJ...974..271L}
}

@ARTICLE{Wilkins2019,
       author = {{Wilkins}, D.~R.},
        title = "{Low-frequency X-ray timing with Gaussian processes and reverberation in the radio-loud AGN 3C 120}",
      journal = {\mnras},
         year = 2019,
        month = oct,
       volume = {489},
       number = {2},
        pages = {1957-1972},
          doi = {10.1093/mnras/stz2269},
archivePrefix = {arXiv},
       eprint = {1908.06099},
 primaryClass = {astro-ph.HE},
       adsurl = {https://ui.adsabs.harvard.edu/abs/2019MNRAS.489.1957W}
}

@ARTICLE{Lewin2022,
       author = {{Lewin}, Collin and {Kara}, Erin and {Wilkins}, Dan and {Mastroserio}, Guglielmo and {Garc{\'\i}a}, Javier A. and {Zhang}, Rachel C. and {Alston}, William N. and {Connors}, Riley and {Dauser}, Thomas and {Fabian}, Andrew and {Ingram}, Adam and {Jiang}, Jiachen and {Lohfink}, Anne and {Lucchini}, Matteo and {Reynolds}, Christopher S. and {Tombesi}, Francesco and {Klis}, Michiel van der and {Wang}, Jingyi},
        title = "{X-Ray Reverberation Mapping of Ark 564 Using Gaussian Process Regression}",
      journal = {\apj},
         year = 2022,
        month = nov,
       volume = {939},
       number = {2},
          eid = {109},
        pages = {109},
          doi = {10.3847/1538-4357/ac978f},
archivePrefix = {arXiv},
       eprint = {2210.01810},
 primaryClass = {astro-ph.HE},
       adsurl = {https://ui.adsabs.harvard.edu/abs/2022ApJ...939..109L}
}

@ARTICLE{Filippenko1989,
       author = {{Filippenko}, Alexei V. and {Sargent}, Wallace L.~W.},
        title = "{Discovery of an Extremely Low Luminosity Seyfert 1 Nucleus in the Dwarf Galaxy NGC 4395}",
      journal = {\apjl},
         year = 1989,
        month = jul,
       volume = {342},
        pages = {L11},
          doi = {10.1086/185472},
       adsurl = {https://ui.adsabs.harvard.edu/abs/1989ApJ...342L..11F}
}

@ARTICLE{Peterson2005,
       author = {{Peterson}, Bradley M. and {Bentz}, Misty C. and {Desroches}, Louis-Benoit and {Filippenko}, Alexei V. and {Ho}, Luis C. and {Kaspi}, Shai and {Laor}, Ari and {Maoz}, Dan and {Moran}, Edward C. and {Pogge}, Richard W. and {Quillen}, Alice C.},
        title = "{Multiwavelength Monitoring of the Dwarf Seyfert 1 Galaxy NGC 4395. I. A Reverberation-based Measurement of the Black Hole Mass}",
      journal = {\apj},
         year = 2005,
        month = oct,
       volume = {632},
       number = {2},
        pages = {799-808},
          doi = {10.1086/444494},
archivePrefix = {arXiv},
       eprint = {astro-ph/0506665},
 primaryClass = {astro-ph},
       adsurl = {https://ui.adsabs.harvard.edu/abs/2005ApJ...632..799P}
}

@ARTICLE{Woo2019,
       author = {{Woo}, Jong-Hak and {Cho}, Hojin and {Gallo}, Elena and {Hodges-Kluck}, Edmund and {Le}, Huynh Anh N. and {Shin}, Jaejin and {Son}, Donghoon and {Horst}, John C.},
        title = "{A 10,000-solar-mass black hole in the nucleus of a bulgeless dwarf galaxy}",
      journal = {Nature Astronomy},
         year = 2019,
        month = jun,
       volume = {3},
        pages = {755-759},
          doi = {10.1038/s41550-019-0790-3},
archivePrefix = {arXiv},
       eprint = {1905.00145},
 primaryClass = {astro-ph.GA},
       adsurl = {https://ui.adsabs.harvard.edu/abs/2019NatAs...3..755W}
}

@ARTICLE{Gehrels2004,
       author = {{Gehrels}, N. and {Chincarini}, G. and {Giommi}, P. and {Mason}, K.~O. and {Nousek}, J.~A. and {Wells}, A.~A. and {White}, N.~E. and {Barthelmy}, S.~D. and {Burrows}, D.~N. and {Cominsky}, L.~R. and {Hurley}, K.~C. and {Marshall}, F.~E. and {M{\'e}sz{\'a}ros}, P. and {Roming}, P.~W.~A. and {Angelini}, L. and {Barbier}, L.~M. and {Belloni}, T. and {Campana}, S. and {Caraveo}, P.~A. and {Chester}, M.~M. and {Citterio}, O. and {Cline}, T.~L. and {Cropper}, M.~S. and {Cummings}, J.~R. and {Dean}, A.~J. and {Feigelson}, E.~D. and {Fenimore}, E.~E. and {Frail}, D.~A. and {Fruchter}, A.~S. and {Garmire}, G.~P. and {Gendreau}, K. and {Ghisellini}, G. and {Greiner}, J. and {Hill}, J.~E. and {Hunsberger}, S.~D. and {Krimm}, H.~A. and {Kulkarni}, S.~R. and {Kumar}, P. and {Lebrun}, F. and {Lloyd-Ronning}, N.~M. and {Markwardt}, C.~B. and {Mattson}, B.~J. and {Mushotzky}, R.~F. and {Norris}, J.~P. and {Osborne}, J. and {Paczynski}, B. and {Palmer}, D.~M. and {Park}, H. -S. and {Parsons}, A.~M. and {Paul}, J. and {Rees}, M.~J. and {Reynolds}, C.~S. and {Rhoads}, J.~E. and {Sasseen}, T.~P. and {Schaefer}, B.~E. and {Short}, A.~T. and {Smale}, A.~P. and {Smith}, I.~A. and {Stella}, L. and {Tagliaferri}, G. and {Takahashi}, T. and {Tashiro}, M. and {Townsley}, L.~K. and {Tueller}, J. and {Turner}, M.~J.~L. and {Vietri}, M. and {Voges}, W. and {Ward}, M.~J. and {Willingale}, R. and {Zerbi}, F.~M. and {Zhang}, W.~W.},
        title = "{The Swift Gamma-Ray Burst Mission}",
      journal = {\apj},
         year = 2004,
        month = aug,
       volume = {611},
       number = {2},
        pages = {1005-1020},
          doi = {10.1086/422091},
archivePrefix = {arXiv},
       eprint = {astro-ph/0405233},
 primaryClass = {astro-ph},
       adsurl = {https://ui.adsabs.harvard.edu/abs/2004ApJ...611.1005G}
}

@ARTICLE{Roming2005,
       author = {{Roming}, Peter W.~A. and {Kennedy}, Thomas E. and {Mason}, Keith O. and {Nousek}, John A. and {Ahr}, Lindy and {Bingham}, Richard E. and {Broos}, Patrick S. and {Carter}, Mary J. and {Hancock}, Barry K. and {Huckle}, Howard E. and {Hunsberger}, S.~D. and {Kawakami}, Hajime and {Killough}, Ronnie and {Koch}, T. Scott and {McLelland}, Michael K. and {Smith}, Kelly and {Smith}, Philip J. and {Soto}, Juan Carlos and {Boyd}, Patricia T. and {Breeveld}, Alice A. and {Holland}, Stephen T. and {Ivanushkina}, Mariya and {Pryzby}, Michael S. and {Still}, Martin D. and {Stock}, Joseph},
        title = "{The Swift Ultra-Violet/Optical Telescope}",
      journal = {\ssr},
         year = 2005,
        month = oct,
       volume = {120},
       number = {3-4},
        pages = {95-142},
          doi = {10.1007/s11214-005-5095-4},
archivePrefix = {arXiv},
       eprint = {astro-ph/0507413},
 primaryClass = {astro-ph},
       adsurl = {https://ui.adsabs.harvard.edu/abs/2005SSRv..120...95R}
}

@ARTICLE{Burrows2005,
       author = {{Burrows}, David N. and {Hill}, J.~E. and {Nousek}, J.~A. and {Kennea}, J.~A. and {Wells}, A. and {Osborne}, J.~P. and {Abbey}, A.~F. and {Beardmore}, A. and {Mukerjee}, K. and {Short}, A.~D.~T. and {Chincarini}, G. and {Campana}, S. and {Citterio}, O. and {Moretti}, A. and {Pagani}, C. and {Tagliaferri}, G. and {Giommi}, P. and {Capalbi}, M. and {Tamburelli}, F. and {Angelini}, L. and {Cusumano}, G. and {Br{\"a}uninger}, H.~W. and {Burkert}, W. and {Hartner}, G.~D.},
        title = "{The Swift X-Ray Telescope}",
      journal = {\ssr},
         year = 2005,
        month = oct,
       volume = {120},
       number = {3-4},
        pages = {165-195},
          doi = {10.1007/s11214-005-5097-2},
archivePrefix = {arXiv},
       eprint = {astro-ph/0508071},
 primaryClass = {astro-ph},
       adsurl = {https://ui.adsabs.harvard.edu/abs/2005SSRv..120..165B}
}

@ARTICLE{Evans2007,
       author = {{Evans}, P.~A. and {Beardmore}, A.~P. and {Page}, K.~L. and {Tyler}, L.~G. and {Osborne}, J.~P. and {Goad}, M.~R. and {O'Brien}, P.~T. and {Vetere}, L. and {Racusin}, J. and {Morris}, D. and {Burrows}, D.~N. and {Capalbi}, M. and {Perri}, M. and {Gehrels}, N. and {Romano}, P.},
        title = "{An online repository of Swift/XRT light curves of {\ensuremath{\gamma}}-ray bursts}",
      journal = {\aap},
         year = 2007,
        month = jul,
       volume = {469},
       number = {1},
        pages = {379-385},
          doi = {10.1051/0004-6361:20077530},
archivePrefix = {arXiv},
       eprint = {0704.0128},
 primaryClass = {astro-ph},
       adsurl = {https://ui.adsabs.harvard.edu/abs/2007A&A...469..379E}
}

@ARTICLE{Cackett2007,
       author = {{Cackett}, Edward M. and {Horne}, Keith and {Winkler}, Hartmut},
        title = "{Testing thermal reprocessing in active galactic nuclei accretion discs}",
      journal = {\mnras},
         year = 2007,
        month = sep,
       volume = {380},
       number = {2},
        pages = {669-682},
          doi = {10.1111/j.1365-2966.2007.12098.x},
archivePrefix = {arXiv},
       eprint = {0706.1464},
 primaryClass = {astro-ph},
       adsurl = {https://ui.adsabs.harvard.edu/abs/2007MNRAS.380..669C}
}

@ARTICLE{Cackett2022,
       author = {{Cackett}, Edward M. and {Zoghbi}, Abderahmen and {Ulrich}, Otho},
        title = "{Frequency-resolved Lags in UV/Optical Continuum Reverberation Mapping}",
      journal = {\apj},
         year = 2022,
        month = jan,
       volume = {925},
       number = {1},
          eid = {29},
        pages = {29},
          doi = {10.3847/1538-4357/ac3913},
archivePrefix = {arXiv},
       eprint = {2109.02155},
 primaryClass = {astro-ph.GA},
       adsurl = {https://ui.adsabs.harvard.edu/abs/2022ApJ...925...29C}
}

@ARTICLE{Miller2010,
       author = {{Miller}, L. and {Turner}, T.~J. and {Reeves}, J.~N. and {Lobban}, A. and {Kraemer}, S.~B. and {Crenshaw}, D.~M.},
        title = "{Spectral variability and reverberation time delays in the Suzaku X-ray spectrum of NGC 4051}",
      journal = {\mnras},
         year = 2010,
        month = mar,
       volume = {403},
       number = {1},
        pages = {196-210},
          doi = {10.1111/j.1365-2966.2009.16149.x},
archivePrefix = {arXiv},
       eprint = {0912.0456},
 primaryClass = {astro-ph.HE},
       adsurl = {https://ui.adsabs.harvard.edu/abs/2010MNRAS.403..196M}
}

@ARTICLE{Zoghbi2013,
       author = {{Zoghbi}, A. and {Reynolds}, C. and {Cackett}, E.~M.},
        title = "{Calculating Time Lags from Unevenly Sampled Light Curves}",
      journal = {\apj},
         year = 2013,
        month = nov,
       volume = {777},
       number = {1},
          eid = {24},
        pages = {24},
          doi = {10.1088/0004-637X/777/1/24},
archivePrefix = {arXiv},
       eprint = {1308.5852},
 primaryClass = {astro-ph.HE},
       adsurl = {https://ui.adsabs.harvard.edu/abs/2013ApJ...777...24Z}
}

@ARTICLE{Zoghbi2021,
       author = {{Zoghbi}, A. and {Miller}, J.~M. and {Cackett}, E.},
        title = "{A Hard Look at Relativistic Reverberation in MCG-5-23-16 and SWIFT J2127.4+5654: Testing the Lamppost Model}",
      journal = {\apj},
         year = 2021,
        month = may,
       volume = {912},
       number = {1},
          eid = {42},
        pages = {42},
          doi = {10.3847/1538-4357/abebd9},
archivePrefix = {arXiv},
       eprint = {2103.04994},
 primaryClass = {astro-ph.HE},
       adsurl = {https://ui.adsabs.harvard.edu/abs/2021ApJ...912...42Z}
}

@ARTICLE{Walton2013,
       author = {{Walton}, D.~J. and {Zoghbi}, A. and {Cackett}, E.~M. and {Uttley}, P. and {Harrison}, F.~A. and {Fabian}, A.~C. and {Kara}, E. and {Miller}, J.~M. and {Reis}, R.~C. and {Reynolds}, C.~S.},
        title = "{Hard X-Ray Lags in Active Galactic Nuclei: Testing the Distant Reverberation Hypothesis with NGC 6814}",
      journal = {\apjl},
         year = 2013,
        month = nov,
       volume = {777},
       number = {2},
          eid = {L23},
        pages = {L23},
          doi = {10.1088/2041-8205/777/2/L23},
archivePrefix = {arXiv},
       eprint = {1310.0822},
 primaryClass = {astro-ph.HE},
       adsurl = {https://ui.adsabs.harvard.edu/abs/2013ApJ...777L..23W}
}

@ARTICLE{Montano2022,
       author = {{Montano}, John W. and {Guo}, Hengxiao and {Barth}, Aaron J. and {U}, Vivian and {Remigio}, Raymond and {Gonz{\'a}lez-Buitrago}, Diego H. and {Hern{\'a}ndez Santisteban}, Juan V.},
        title = "{Optical Continuum Reverberation in the Dwarf Seyfert Nucleus of NGC 4395}",
      journal = {\apjl},
         year = 2022,
        month = aug,
       volume = {934},
       number = {2},
          eid = {L37},
        pages = {L37},
          doi = {10.3847/2041-8213/ac7e54},
archivePrefix = {arXiv},
       eprint = {2205.13620},
 primaryClass = {astro-ph.GA},
       adsurl = {https://ui.adsabs.harvard.edu/abs/2022ApJ...934L..37M}
}

@ARTICLE{McHardy2023,
       author = {{McHardy}, I.~M. and {Beard}, M. and {Breedt}, E. and {Knapen}, J.~H. and {Vincentelli}, F.~M. and {Veresvarska}, M. and {Dhillon}, V.~S. and {Marsh}, T.~R. and {Littlefair}, S.~P. and {Horne}, K. and {Glew}, R. and {Goad}, M.~R. and {Kammoun}, E. and {Emmanoulopoulos}, D.},
        title = "{First detection of the outer edge of an AGN accretion disc: very fast multiband optical variability of NGC 4395 with GTC/HiPERCAM and LT/IO:O}",
      journal = {\mnras},
         year = 2023,
        month = mar,
       volume = {519},
       number = {3},
        pages = {3366-3382},
          doi = {10.1093/mnras/stac3651},
archivePrefix = {arXiv},
       eprint = {2212.08015},
 primaryClass = {astro-ph.GA},
       adsurl = {https://ui.adsabs.harvard.edu/abs/2023MNRAS.519.3366M}
}

@ARTICLE{Cameron2012,
       author = {{Cameron}, D.~T. and {McHardy}, I. and {Dwelly}, T. and {Breedt}, E. and {Uttley}, P. and {Lira}, P. and {Arevalo}, P.},
        title = "{Correlated X-ray/ultraviolet/optical variability in the very low mass AGN NGC 4395}",
      journal = {\mnras},
         year = 2012,
        month = may,
       volume = {422},
       number = {1},
        pages = {902-912},
          doi = {10.1111/j.1365-2966.2012.20677.x},
archivePrefix = {arXiv},
       eprint = {1202.1184},
 primaryClass = {astro-ph.HE},
       adsurl = {https://ui.adsabs.harvard.edu/abs/2012MNRAS.422..902C}
}

@ARTICLE{Lewin2023,
       author = {{Lewin}, Collin and {Kara}, Erin and {Cackett}, Edward M. and {Wilkins}, Dan and {Panagiotou}, Christos and {Garc{\'\i}a}, Javier A. and {Gelbord}, Jonathan},
        title = "{X-Ray/UVOIR Frequency-resolved Time Lag Analysis of Mrk 335 Reveals Accretion Disk Reprocessing}",
      journal = {\apj},
         year = 2023,
        month = sep,
       volume = {954},
       number = {1},
          eid = {33},
        pages = {33},
          doi = {10.3847/1538-4357/ace77b},
archivePrefix = {arXiv},
       eprint = {2307.11145},
 primaryClass = {astro-ph.HE},
       adsurl = {https://ui.adsabs.harvard.edu/abs/2023ApJ...954...33L}
}

@ARTICLE{Uttley2014,
       author = {{Uttley}, P. and {Cackett}, E.~M. and {Fabian}, A.~C. and {Kara}, E. and {Wilkins}, D.~R.},
        title = "{X-ray reverberation around accreting black holes}",
      journal = {\aapr},
         year = 2014,
        month = aug,
       volume = {22},
          eid = {72},
        pages = {72},
          doi = {10.1007/s00159-014-0072-0},
archivePrefix = {arXiv},
       eprint = {1405.6575},
 primaryClass = {astro-ph.HE},
       adsurl = {https://ui.adsabs.harvard.edu/abs/2014A&ARv..22...72U}
}

@ARTICLE{Fabian2009,
       author = {{Fabian}, A.~C. and {Zoghbi}, A. and {Ross}, R.~R. and {Uttley}, P. and {Gallo}, L.~C. and {Brandt}, W.~N. and {Blustin}, A.~J. and {Boller}, T. and {Caballero-Garcia}, M.~D. and {Larsson}, J. and {Miller}, J.~M. and {Miniutti}, G. and {Ponti}, G. and {Reis}, R.~C. and {Reynolds}, C.~S. and {Tanaka}, Y. and {Young}, A.~J.},
        title = "{Broad line emission from iron K- and L-shell transitions in the active galaxy 1H0707-495}",
      journal = {\nat},
         year = 2009,
        month = may,
       volume = {459},
       number = {7246},
        pages = {540-542},
          doi = {10.1038/nature08007},
       adsurl = {https://ui.adsabs.harvard.edu/abs/2009Natur.459..540F}
}

@ARTICLE{Kara2015,
       author = {{Kara}, E. and {Zoghbi}, A. and {Marinucci}, A. and {Walton}, D.~J. and {Fabian}, A.~C. and {Risaliti}, G. and {Boggs}, S.~E. and {Christensen}, F.~E. and {Fuerst}, F. and {Hailey}, C.~J. and {Harrison}, F.~A. and {Matt}, G. and {Parker}, M.~L. and {Reynolds}, C.~S. and {Stern}, D. and {Zhang}, W.~W.},
        title = "{Iron K and Compton hump reverberation in SWIFT J2127.4+5654 and NGC 1365 revealed by NuSTAR and XMM-Newton}",
      journal = {\mnras},
         year = 2015,
        month = jan,
       volume = {446},
       number = {1},
        pages = {737-749},
          doi = {10.1093/mnras/stu2136},
archivePrefix = {arXiv},
       eprint = {1410.3357},
 primaryClass = {astro-ph.HE},
       adsurl = {https://ui.adsabs.harvard.edu/abs/2015MNRAS.446..737K}
}

@ARTICLE{2018AJ....156..123A,
       author = {{Astropy Collaboration} and {Price-Whelan}, A.~M. and {Sip{\H{o}}cz}, B.~M. and {G{\"u}nther}, H.~M. and {Lim}, P.~L. and {Crawford}, S.~M. and {Conseil}, S. and {Shupe}, D.~L. and {Craig}, M.~W. and {Dencheva}, N. and {Ginsburg}, A. and {VanderPlas}, J.~T. and {Bradley}, L.~D. and {P{\'e}rez-Su{\'a}rez}, D. and {de Val-Borro}, M. and {Aldcroft}, T.~L. and {Cruz}, K.~L. and {Robitaille}, T.~P. and {Tollerud}, E.~J. and {Ardelean}, C. and {Babej}, T. and {Bach}, Y.~P. and {Bachetti}, M. and {Bakanov}, A.~V. and {Bamford}, S.~P. and {Barentsen}, G. and {Barmby}, P. and {Baumbach}, A. and {Berry}, K.~L. and {Biscani}, F. and {Boquien}, M. and {Bostroem}, K.~A. and {Bouma}, L.~G. and {Brammer}, G.~B. and {Bray}, E.~M. and {Breytenbach}, H. and {Buddelmeijer}, H. and {Burke}, D.~J. and {Calderone}, G. and {Cano Rodr{\'\i}guez}, J.~L. and {Cara}, M. and {Cardoso}, J.~V.~M. and {Cheedella}, S. and {Copin}, Y. and {Corrales}, L. and {Crichton}, D. and {D'Avella}, D. and {Deil}, C. and {Depagne}, {\'E}. and {Dietrich}, J.~P. and {Donath}, A. and {Droettboom}, M. and {Earl}, N. and {Erben}, T. and {Fabbro}, S. and {Ferreira}, L.~A. and {Finethy}, T. and {Fox}, R.~T. and {Garrison}, L.~H. and {Gibbons}, S.~L.~J. and {Goldstein}, D.~A. and {Gommers}, R. and {Greco}, J.~P. and {Greenfield}, P. and {Groener}, A.~M. and {Grollier}, F. and {Hagen}, A. and {Hirst}, P. and {Homeier}, D. and {Horton}, A.~J. and {Hosseinzadeh}, G. and {Hu}, L. and {Hunkeler}, J.~S. and {Ivezi{\'c}}, {\v{Z}}. and {Jain}, A. and {Jenness}, T. and {Kanarek}, G. and {Kendrew}, S. and {Kern}, N.~S. and {Kerzendorf}, W.~E. and {Khvalko}, A. and {King}, J. and {Kirkby}, D. and {Kulkarni}, A.~M. and {Kumar}, A. and {Lee}, A. and {Lenz}, D. and {Littlefair}, S.~P. and {Ma}, Z. and {Macleod}, D.~M. and {Mastropietro}, M. and {McCully}, C. and {Montagnac}, S. and {Morris}, B.~M. and {Mueller}, M. and {Mumford}, S.~J. and {Muna}, D. and {Murphy}, N.~A. and {Nelson}, S. and {Nguyen}, G.~H. and {Ninan}, J.~P. and {N{\"o}the}, M. and {Ogaz}, S. and {Oh}, S. and {Parejko}, J.~K. and {Parley}, N. and {Pascual}, S. and {Patil}, R. and {Patil}, A.~A. and {Plunkett}, A.~L. and {Prochaska}, J.~X. and {Rastogi}, T. and {Reddy Janga}, V. and {Sabater}, J. and {Sakurikar}, P. and {Seifert}, M. and {Sherbert}, L.~E. and {Sherwood-Taylor}, H. and {Shih}, A.~Y. and {Sick}, J. and {Silbiger}, M.~T. and {Singanamalla}, S. and {Singer}, L.~P. and {Sladen}, P.~H. and {Sooley}, K.~A. and {Sornarajah}, S. and {Streicher}, O. and {Teuben}, P. and {Thomas}, S.~W. and {Tremblay}, G.~R. and {Turner}, J.~E.~H. and {Terr{\'o}n}, V. and {van Kerkwijk}, M.~H. and {de la Vega}, A. and {Watkins}, L.~L. and {Weaver}, B.~A. and {Whitmore}, J.~B. and {Woillez}, J. and {Zabalza}, V. and {Astropy Contributors}},
        title = "{The Astropy Project: Building an Open-science Project and Status of the v2.0 Core Package}",
      journal = {\aj},
         year = 2018,
        month = sep,
       volume = {156},
       number = {3},
          eid = {123},
        pages = {123},
          doi = {10.3847/1538-3881/aabc4f},
archivePrefix = {arXiv},
       eprint = {1801.02634},
 primaryClass = {astro-ph.IM},
       adsurl = {https://ui.adsabs.harvard.edu/abs/2018AJ....156..123A}
}

@ARTICLE{2013A&A...558A..33A,
       author = {{Astropy Collaboration} and {Robitaille}, Thomas P. and
         {Tollerud}, Erik J. and {Greenfield}, Perry and {Droettboom}, Michael and
         {Bray}, Erik and {Aldcroft}, Tom and {Davis}, Matt and
         {Ginsburg}, Adam and {Price-Whelan}, Adrian M. and
         {Kerzendorf}, Wolfgang E. and {Conley}, Alexander and {Crighton}, Neil and
         {Barbary}, Kyle and {Muna}, Demitri and {Ferguson}, Henry and
         {Grollier}, Fr{\'e}d{\'e}ric and {Parikh}, Madhura M. and
         {Nair}, Prasanth H. and {Unther}, Hans M. and {Deil}, Christoph and
         {Woillez}, Julien and {Conseil}, Simon and {Kramer}, Roban and
         {Turner}, James E.~H. and {Singer}, Leo and {Fox}, Ryan and
         {Weaver}, Benjamin A. and {Zabalza}, Victor and {Edwards}, Zachary I. and
         {Azalee Bostroem}, K. and {Burke}, D.~J. and {Casey}, Andrew R. and
         {Crawford}, Steven M. and {Dencheva}, Nadia and {Ely}, Justin and
         {Jenness}, Tim and {Labrie}, Kathleen and {Lim}, Pey Lian and
         {Pierfederici}, Francesco and {Pontzen}, Andrew and {Ptak}, Andy and
         {Refsdal}, Brian and {Servillat}, Mathieu and {Streicher}, Ole},
        title = "{Astropy: A community Python package for astronomy}",
      journal = {\aap},
         year = "2013",
        month = "Oct",
       volume = {558},
          eid = {A33},
        pages = {A33},
          doi = {10.1051/0004-6361/201322068},
archivePrefix = {arXiv},
       eprint = {1307.6212},
 primaryClass = {astro-ph.IM},
       adsurl = {https://ui.adsabs.harvard.edu/abs/2013A&A...558A..33A}
}

@ARTICLE{Sun2020,
       author = {{Sun}, Mouyuan and {Xue}, Yongquan and {Brandt}, W.~N. and {Gu}, Wei-Min and {Trump}, Jonathan R. and {Cai}, Zhenyi and {He}, Zhicheng and {Lin}, Da-bin and {Liu}, Tong and {Wang}, Junxian},
        title = "{Corona-heated Accretion-disk Reprocessing: A Physical Model to Decipher the Melody of AGN UV/Optical Twinkling}",
      journal = {\apj},
         year = 2020,
        month = mar,
       volume = {891},
       number = {2},
          eid = {178},
        pages = {178},
          doi = {10.3847/1538-4357/ab789e},
archivePrefix = {arXiv},
       eprint = {2002.08564},
 primaryClass = {astro-ph.HE},
       adsurl = {https://ui.adsabs.harvard.edu/abs/2020ApJ...891..178S}
}

@ARTICLE{Sun2020Aquasar,
       author = {{Sun}, Mouyuan and {Xue}, Yongquan and {Guo}, Hengxiao and {Wang}, Junxian and {Brandt}, W.~N. and {Trump}, Jonathan R. and {He}, Zhicheng and {Liu}, Tong and {Wu}, Jianfeng and {Li}, Haikun},
        title = "{Modeling Quasar UV/Optical Variability with the Corona-heated Accretion-disk Reprocessing (CHAR) Model}",
      journal = {\apj},
         year = 2020,
        month = oct,
       volume = {902},
       number = {1},
          eid = {7},
        pages = {7},
          doi = {10.3847/1538-4357/abb1c4},
archivePrefix = {arXiv},
       eprint = {2008.09967},
 primaryClass = {astro-ph.HE},
       adsurl = {https://ui.adsabs.harvard.edu/abs/2020ApJ...902....7S}
}

@ARTICLE{Chen2024,
       author = {{Chen}, Jie and {Sun}, Mouyuan and {Zhang}, Zhi-Xiang},
        title = "{Corona-heated Accretion-disk Reprocessing: Frequency-resolved Lag Predictions for UV/Optical Reverberation Mapping of Active Galactic Nuclei}",
      journal = {\apj},
         year = 2024,
        month = feb,
       volume = {962},
       number = {2},
          eid = {134},
        pages = {134},
          doi = {10.3847/1538-4357/ad16ea},
archivePrefix = {arXiv},
       eprint = {2312.09590},
 primaryClass = {astro-ph.HE},
       adsurl = {https://ui.adsabs.harvard.edu/abs/2024ApJ...962..134C}
}

@ARTICLE{Drewes2026,
       author = {{Drewes}, Farin and {Vieliute}, Roberta and {Hern{\'a}ndez Santisteban}, Juan V. and {Horne}, Keith and {Barth}, Aaron J. and {Cackett}, Edward M. and {Romero Colmenero}, Encarni and {Goad}, Michael R. and {Kaspi}, Shai and {Landt}, Hermine and {Lira}, Paulina and {Netzer}, Hagai and {Vestergaard}, Marianne and {Winkler}, Hartmut},
        title = "{A phenomenological study of the accretion disc in the super-Eddington AGN I Zw 1}",
      journal = {\mnras},
         year = 2026,
        month = mar,
       volume = {546},
       number = {3},
          eid = {stag067},
        pages = {stag067},
          doi = {10.1093/mnras/stag067},
archivePrefix = {arXiv},
       eprint = {2601.05818},
 primaryClass = {astro-ph.GA},
       adsurl = {https://ui.adsabs.harvard.edu/abs/2026MNRAS.546ag067D}
}

@ARTICLE{Barua2026,
       author = {{Barua}, Samuzal and {Guo}, Hengxiao and {Gu}, Minfeng and {Zuo}, Wenwen},
        title = "{Compton hump reverberation lag in the bright Seyfert 1 galaxy IC 4329A with NuSTAR}",
      journal = {arXiv e-prints},
         year = 2026,
        month = jan,
          eid = {arXiv:2601.21537},
        pages = {arXiv:2601.21537},
          doi = {10.48550/arXiv.2601.21537},
archivePrefix = {arXiv},
       eprint = {2601.21537},
 primaryClass = {astro-ph.HE},
       adsurl = {https://ui.adsabs.harvard.edu/abs/2026arXiv260121537B}
}

@ARTICLE{Collier1999,
       author = {{Collier}, Stefan and {Horne}, Keith and {Wanders}, Ignaz and {Peterson}, Bradley M.},
        title = "{A new direct method for measuring the Hubble constant from reverberating accretion discs in active galaxies}",
      journal = {\mnras},
         year = 1999,
        month = jan,
       volume = {302},
       number = {1},
        pages = {L24-L28},
          doi = {10.1046/j.1365-8711.1999.02250.x},
archivePrefix = {arXiv},
       eprint = {astro-ph/9811278},
 primaryClass = {astro-ph},
       adsurl = {https://ui.adsabs.harvard.edu/abs/1999MNRAS.302L..24C}
}

@ARTICLE{Edelson2019,
       author = {{Edelson}, R. and {Gelbord}, J. and {Cackett}, E. and {Peterson}, B.~M. and {Horne}, K. and {Barth}, A.~J. and {Starkey}, D.~A. and {Bentz}, M. and {Brandt}, W.~N. and {Goad}, M. and {Joner}, M. and {Korista}, K. and {Netzer}, H. and {Page}, K. and {Uttley}, P. and {Vaughan}, S. and {Breeveld}, A. and {Cenko}, S.~B. and {Done}, C. and {Evans}, P. and {Fausnaugh}, M. and {Ferland}, G. and {Gonzalez-Buitrago}, D. and {Gropp}, J. and {Grupe}, D. and {Kaastra}, J. and {Kennea}, J. and {Kriss}, G. and {Mathur}, S. and {Mehdipour}, M. and {Mudd}, D. and {Nousek}, J. and {Schmidt}, T. and {Vestergaard}, M. and {Villforth}, C.},
        title = "{The First Swift Intensive AGN Accretion Disk Reverberation Mapping Survey}",
      journal = {\apj},
         year = 2019,
        month = jan,
       volume = {870},
       number = {2},
          eid = {123},
        pages = {123},
          doi = {10.3847/1538-4357/aaf3b4},
archivePrefix = {arXiv},
       eprint = {1811.07956},
 primaryClass = {astro-ph.HE},
       adsurl = {https://ui.adsabs.harvard.edu/abs/2019ApJ...870..123E}
}

@ARTICLE{YuPan2026,
       author = {{Pan}, Yu and {Guo}, Hengxiao and {Liu}, Chenxu and {Chen}, Xinlei and {Fang}, Yuan and {Zhang}, Jinghua and {Zuo}, Wenwen and {Edwards}, Philip G. and {Stevens}, Jamie and {Fu}, Manqi and {Sun}, Mouyuan and {Cai}, Zhen-yi and {Du}, Guowang and {Zou}, Xingzhu and {Wang}, Tao and {Zhu}, Xufeng and {Liu}, Xiangkun and {Liu}, Xiaowei},
        title = "{The Intermediate-Mass Black Hole Reverberation Mapping Project: Stable Optical Continuum Lags of an IMBH in the Dwarf Galaxy NGC 4395 Over Years}",
      journal = {arXiv e-prints},
         year = 2026,
        month = jan,
          eid = {arXiv:2601.14787},
        pages = {arXiv:2601.14787},
          doi = {10.48550/arXiv.2601.14787},
archivePrefix = {arXiv},
       eprint = {2601.14787},
 primaryClass = {astro-ph.GA},
       adsurl = {https://ui.adsabs.harvard.edu/abs/2026arXiv260114787P}
}

@ARTICLE{Panagiotou2025,
       author = {{Panagiotou}, Christos and {Papadakis}, Iossif and {Kara}, Erin and {Papoutsis}, Marios and {Cackett}, Edward M. and {Dov{\v{c}}iak}, Michal and {Garc{\'\i}a}, Javier A. and {Kammoun}, Elias and {Lewin}, Collin},
        title = "{Frequency-resolved Time Lags due to X-Ray Disk Reprocessing in AGN}",
      journal = {\apj},
         year = 2025,
        month = apr,
       volume = {983},
       number = {2},
          eid = {132},
        pages = {132},
          doi = {10.3847/1538-4357/adbf95},
archivePrefix = {arXiv},
       eprint = {2503.09036},
 primaryClass = {astro-ph.GA},
       adsurl = {https://ui.adsabs.harvard.edu/abs/2025ApJ...983..132P}
}

@ARTICLE{Miller2026,
       author = {{Miller}, Jake A. and {Cackett}, Edward M. and {Bentz}, Misty C. and {Goad}, Michael R. and {Korista}, Kirk T. and {McHardy}, Ian M. and {Carroll}, Russell W.},
        title = "{Continuum Reverberation Mapping of 18 Active Galactic Nuclei over 4 Yr}",
      journal = {\apj},
         year = 2026,
        month = jan,
       volume = {997},
       number = {1},
          eid = {62},
        pages = {62},
          doi = {10.3847/1538-4357/ae1c44},
archivePrefix = {arXiv},
       eprint = {2511.05669},
 primaryClass = {astro-ph.GA},
       adsurl = {https://ui.adsabs.harvard.edu/abs/2026ApJ...997...62M}
}

@ARTICLE{Cho2021,
       author = {{Cho}, Hojin and {Woo}, Jong-Hak and {Treu}, Tommaso and {Williams}, Peter R. and {Armen}, Stephen F. and {Barth}, Aaron J. and {Bennert}, Vardha N. and {Cho}, Wanjin and {Filippenko}, Alexei V. and {Gallo}, Elena and {Geum}, Jaehyuk and {Gonz{\'a}lez-Buitrago}, Diego and {G{\"u}ltekin}, Kayhan and {Hodges-Kluck}, Edmund and {Horst}, John C. and {Hwang}, Seong Hyeon and {Kang}, Wonseok and {Kim}, Minjin and {Kim}, Taewoo and {Leonard}, Douglas C. and {Malkan}, Matthew A. and {Remigio}, Raymond P. and {Sand}, David J. and {Shin}, Jaejin and {Son}, Donghoon and {Sung}, Hyun-il and {U}, Vivian},
        title = "{H{\ensuremath{\alpha}} Reverberation Mapping of the Intermediate-mass Active Galactic Nucleus in NGC 4395}",
      journal = {\apj},
         year = 2021,
        month = nov,
       volume = {921},
       number = {2},
          eid = {98},
        pages = {98},
          doi = {10.3847/1538-4357/ac1e92},
archivePrefix = {arXiv},
       eprint = {2108.07756},
 primaryClass = {astro-ph.GA},
       adsurl = {https://ui.adsabs.harvard.edu/abs/2021ApJ...921...98C}
}

@ARTICLE{GuHuapeng2024,
       author = {{Gu}, Huapeng and {Wu}, Xue-Bing and {Wen}, Yuhan and {Ma}, Qinchun and {Guo}, Hengxiao},
        title = "{H {\ensuremath{\alpha}} reverberation mapping from broad-band photometry of dwarf type 1 Seyfert galaxy NGC 4395}",
      journal = {\mnras},
         year = 2024,
        month = jun,
       volume = {530},
       number = {4},
        pages = {3578-3588},
          doi = {10.1093/mnras/stae1063},
archivePrefix = {arXiv},
       eprint = {2404.11495},
 primaryClass = {astro-ph.GA},
       adsurl = {https://ui.adsabs.harvard.edu/abs/2024MNRAS.530.3578G}
}

@ARTICLE{Feng2026,
       author = {{Feng}, Hai-Cheng and {Li}, Sha-Sha and {Sun}, Mouyuan and {Pinto}, Ciro and {Zhou}, Shuying and {Xu}, Yerong and {Bai}, J.~M. and {Dalla Bont{\`a}}, Elena and {Dong}, ZhongNan and {Kumari}, Neeraj and {Lin}, Jiaqi and {Liu}, H.~T. and {Lu}, Kai-Xing and {Ma}, Bin and {Mao}, Ji-Rong and {Nardini}, Emanuele and {Piconcelli}, Enrico and {Pintore}, Fabio and {Wang}, Jian-Guo and {Xiong}, Ding-Rong},
        title = "{Discovery of a Luminosity-dependent Continuum Lag in NGC 4151 from Photometric and Spectroscopic Continuum Reverberation Mapping}",
      journal = {\apj},
         year = 2026,
        month = feb,
       volume = {997},
       number = {2},
          eid = {326},
        pages = {326},
          doi = {10.3847/1538-4357/ae30db},
archivePrefix = {arXiv},
       eprint = {2512.18276},
 primaryClass = {astro-ph.GA},
       adsurl = {https://ui.adsabs.harvard.edu/abs/2026ApJ...997..326F}
}

@ARTICLE{Thim2004,
       author = {{Thim}, F. and {Hoessel}, J.~G. and {Saha}, A. and {Claver}, J. and {Dolphin}, A. and {Tammann}, G.~A.},
        title = "{Cepheids and Long-Period Variables in NGC 4395}",
      journal = {\aj},
         year = 2004,
        month = apr,
       volume = {127},
       number = {4},
        pages = {2322-2343},
          doi = {10.1086/382244},
archivePrefix = {arXiv},
       eprint = {astro-ph/0401558},
 primaryClass = {astro-ph},
       adsurl = {https://ui.adsabs.harvard.edu/abs/2004AJ....127.2322T}
}

@ARTICLE{denBrok2015,
       author = {{den Brok}, Mark and {Seth}, Anil C. and {Barth}, Aaron J. and {Carson}, Daniel J. and {Neumayer}, Nadine and {Cappellari}, Michele and {Debattista}, Victor P. and {Ho}, Luis C. and {Hood}, Carol E. and {McDermid}, Richard M.},
        title = "{Measuring the Mass of the Central Black Hole in the Bulgeless Galaxy NGC 4395 from Gas Dynamical Modeling}",
      journal = {\apj},
         year = 2015,
        month = aug,
       volume = {809},
       number = {1},
          eid = {101},
        pages = {101},
          doi = {10.1088/0004-637X/809/1/101},
archivePrefix = {arXiv},
       eprint = {1507.04358},
 primaryClass = {astro-ph.GA},
       adsurl = {https://ui.adsabs.harvard.edu/abs/2015ApJ...809..101D}
}

@ARTICLE{Kynoch2026,
       author = {{Kynoch}, D. and {McHardy}, I.~M. and {Cackett}, E.~M. and {Gelbord}, J. and {Hern{\'a}ndez Santisteban}, J.~V. and {Horne}, K. and {Miller}, J.~A. and {Netzer}, H. and {Done}, C. and {Edelson}, R. and {Fausnaugh}, M.~M. and {Goad}, M.~R. and {Peterson}, B.~M. and {Vincentelli}, F.~M.},
        title = "{Intensive X-Ray/UVOIR continuum reverberation mapping of the Seyfert AGN MCG +08─11─11}",
      journal = {\mnras},
         year = 2026,
        month = mar,
       volume = {546},
       number = {3},
          eid = {stag025},
        pages = {stag025},
          doi = {10.1093/mnras/stag025},
archivePrefix = {arXiv},
       eprint = {2511.05342},
 primaryClass = {astro-ph.GA},
       adsurl = {https://ui.adsabs.harvard.edu/abs/2026MNRAS.546ag025K}
}

@ARTICLE{Kelly2009,
       author = {{Kelly}, Brandon C. and {Bechtold}, Jill and {Siemiginowska}, Aneta},
        title = "{Are the Variations in Quasar Optical Flux Driven by Thermal Fluctuations?}",
      journal = {\apj},
         year = 2009,
        month = jun,
       volume = {698},
       number = {1},
        pages = {895-910},
          doi = {10.1088/0004-637X/698/1/895},
archivePrefix = {arXiv},
       eprint = {0903.5315},
 primaryClass = {astro-ph.CO},
       adsurl = {https://ui.adsabs.harvard.edu/abs/2009ApJ...698..895K}
}

@ARTICLE{Panagiotou2022,
       author = {{Panagiotou}, Christos and {Kara}, Erin and {Dov{\v{c}}iak}, Michal},
        title = "{Explaining the Moderate UV/X-Ray Correlation in AGN}",
      journal = {\apj},
         year = 2022,
        month = dec,
       volume = {941},
       number = {1},
          eid = {57},
        pages = {57},
          doi = {10.3847/1538-4357/aca2a4},
archivePrefix = {arXiv},
       eprint = {2211.06963},
 primaryClass = {astro-ph.GA},
       adsurl = {https://ui.adsabs.harvard.edu/abs/2022ApJ...941...57P}
}

@ARTICLE{Bentz2013,
       author = {{Bentz}, Misty C. and {Denney}, Kelly D. and {Grier}, Catherine J. and {Barth}, Aaron J. and {Peterson}, Bradley M. and {Vestergaard}, Marianne and {Bennert}, Vardha N. and {Canalizo}, Gabriela and {De Rosa}, Gisella and {Filippenko}, Alexei V. and {Gates}, Elinor L. and {Greene}, Jenny E. and {Li}, Weidong and {Malkan}, Matthew A. and {Pogge}, Richard W. and {Stern}, Daniel and {Treu}, Tommaso and {Woo}, Jong-Hak},
        title = "{The Low-luminosity End of the Radius-Luminosity Relationship for Active Galactic Nuclei}",
      journal = {\apj},
         year = 2013,
        month = apr,
       volume = {767},
       number = {2},
          eid = {149},
        pages = {149},
          doi = {10.1088/0004-637X/767/2/149},
archivePrefix = {arXiv},
       eprint = {1303.1742},
 primaryClass = {astro-ph.CO},
       adsurl = {https://ui.adsabs.harvard.edu/abs/2013ApJ...767..149B}
}

@book{brockwell2002,
  title={Introduction to time series and forecasting},
  author={Brockwell, Peter J and Davis, Richard A},
  year={2002},
  publisher={Springer}
}

@ARTICLE{Timmer1995,
       author = {{Timmer}, J. and {K{\"o}nig}, M.},
        title = "{On generating power law noise.}",
      journal = {\aap},
         year = 1995,
        month = aug,
       volume = {300},
        pages = {707},
       adsurl = {https://ui.adsabs.harvard.edu/abs/1995A&A...300..707T}
}
\bibliographystyle{aasjournalv7}

\end{document}